\pdfoutput=1
\documentclass[aps,prx,reprint,superscriptaddress,longbibliography,floatfix,nofootinbib]{revtex4-2}

\usepackage[T1]{fontenc}
\usepackage{amsmath,amssymb}
\usepackage{bm}
\usepackage{graphicx}
\usepackage{booktabs}
\usepackage{array}
\usepackage{xcolor}
\definecolor{prxblue}{RGB}{0,60,130}
\definecolor{ink}{HTML}{1A1A1A}
\definecolor{peccol}{HTML}{111111}
\definecolor{qedcol}{HTML}{B80F48}
\definecolor{hybcol}{HTML}{008A45}
\definecolor{ambercol}{HTML}{E65100}
\definecolor{slate}{HTML}{4A4A4A}
\usepackage[colorlinks=true,linkcolor=prxblue,citecolor=prxblue,urlcolor=prxblue]{hyperref}
\usepackage{tikz}
\usetikzlibrary{
  positioning,
  calc,
  fit,
  backgrounds,
  arrows.meta,
  decorations.pathreplacing,
  patterns,
  shapes.geometric,
  shapes.symbols
}

\graphicspath{{figs/}}
\newcommand{\Om}{\Omega}
\newcommand{\Lam}{\Lambda}

\newcommand{\id}{\mathbb{I}}

\tikzset{
  qwire/.style={line width=0.68pt, ink},
  awire/.style={line width=0.58pt, slate},
  cwire/.style={double, double distance=1.2pt, line width=0.5pt, ink},
  flow/.style={-{Stealth[length=1.9mm, width=1.3mm]}, line width=0.78pt, ink},
  sflow/.style={-{Stealth[length=1.6mm, width=1.1mm]}, line width=0.65pt, slate},
  gate/.style={draw=ink, fill=white, line width=0.65pt, inner sep=1pt, font=\scriptsize},
  noise/.style={
    starburst, starburst points=15, starburst point height=1.5pt,
    draw=ambercol, fill=ambercol!22, line width=0.65pt,
    inner sep=0.4pt, minimum size=0.38cm, font=\scriptsize
  },
  pecop/.style={
    draw=peccol, fill=peccol!14, line width=0.68pt,
    minimum width=0.42cm, minimum height=0.78cm, inner sep=0.5pt, font=\scriptsize
  },
  hybop/.style={
    draw=hybcol, fill=hybcol!24, line width=0.72pt,
    minimum width=0.42cm, minimum height=0.78cm, inner sep=0.5pt, font=\scriptsize
  },
  chkbox/.style={
    draw=qedcol, fill=qedcol!16, line width=0.75pt,
    minimum width=0.54cm, inner sep=1pt, font=\scriptsize, align=center
  },
  estbox/.style={
    fill=white, line width=0.75pt, rounded corners=1.2pt,
    inner sep=3.5pt, align=center, font=\footnotesize
  },
  dec/.style={
    diamond, aspect=1.35, draw=ink, fill=white, line width=0.6pt,
    inner sep=0.6pt, font=\tiny
  },
  card/.style={draw=ink!65, fill=white, line width=0.55pt, rounded corners=1.2pt}
}

\newcommand{\qmeter}[2]{%
  \begin{scope}[shift={(#1,#2)}]
    \draw[draw=ink, fill=white, line width=0.6pt] (-0.15,-0.13) rectangle (0.15,0.13);
    \draw[ink, line width=0.5pt] (-0.10,-0.07) arc (160:20:0.11);
    \draw[ink, line width=0.5pt, -{Stealth[length=0.9mm, width=0.7mm]}] (0,-0.07) -- (0.08,0.08);
  \end{scope}
}

\newcommand{\qcnot}[3]{%
  \draw[ink, line width=0.68pt] (#1,#2) -- (#1,#3);
  \fill[ink] (#1,#2) circle (1.4pt);
  \draw[ink, fill=white, line width=0.65pt] (#1,#3) circle (3.2pt);
  \draw[ink, line width=0.6pt] (#1,#3) ++(-3.2pt,0) -- ++(6.4pt,0);
  \draw[ink, line width=0.6pt] (#1,#3) ++(0,-3.2pt) -- ++(0,6.4pt);
}

\makeatletter
\def\l@subsection#1#2{}
\def\l@subsubsection#1#2{}
\makeatother

\begin{document}

\title{When error detection beats error mitigation in Hamiltonian simulation}
\author{Yichen Xie}
\email{s21325@lsc.hk}
\affiliation{La Salle College, Hong Kong}

\author{Songqinghao Yang}
\affiliation{Cavendish Lab., Department of Physics, University of Cambridge, Cambridge, UK}

\begin{abstract}
Simulating quantum dynamics on near-term and early fault-tolerant processors requires suppressing gate noise without the heavy qubit cost of full error correction. Two common approaches are quantum error detection (QED), which adds check gates and discards faulty runs, and probabilistic error cancellation (PEC), which removes noise on average at an exponential sampling cost. Yet benchmarks usually compare them by shot variance or logical fidelity, leaving unclear which method actually uses fewer physical gates to reach a target accuracy. Counting total physical CNOTs needed to reach a root-mean-square error of 0.01 across seven Trotterized spin and fermion models, we show that lower variance often fails to save gates. Even though compiled gate counts accurately predict where Iceberg-code QED beats unencoded PEC in variance, errors that slip past the checks leave a systematic bias that already exceeds 0.01 at over half of those crossovers. Combining QED with a targeted PEC inverse that cancels only undetected faults suppresses this bias without paying to cancel errors that checks already discard. An exact finite-sample analysis of the resulting ratio estimator shows that this hybrid cuts four-spin CNOT costs against exact evolution by $2.9\times$ to $3.8\times$ when encoding adds few gates (XXZ and fermion ring), but loses to unencoded methods when local fields inflate the circuit (transverse-field Ising). On noisy hardware, stopping failed runs early recovers most of the CNOT efficiency lost to 1\% mid-circuit readout errors, whereas generic qubit routing on sparse chips introduces undetected faults inside check circuits. Finally, by tracking only the four stabilizer syndrome outcomes in time linear in the gate count, we select the check schedule and guarantee more than twofold CNOT savings over termwise-compiled, gatewise PEC on four-spin XXZ beforehand, without simulating the quantum state.
\end{abstract}

\maketitle

\makeatletter
{%
  \hypersetup{linkcolor=black}%
  \def\l@f@section{\addpenalty{\@secpenalty}\addvspace{0.5em plus\p@}}%
  \tableofcontents
}
\makeatother

\section{Introduction}
\label{sec:intro}

Simulating quantum many-body dynamics is a primary application of quantum computers~\cite{feynman1982,lloyd1996}. On near-term and early fault-tolerant processors, two-qubit gate errors remain the main barrier to accurate simulation, motivating noise-suppression methods that avoid the qubit cost of full quantum error correction. Two leading options are probabilistic error cancellation (PEC), which samples signed local corrections to invert a characterized noise channel on average~\cite{temme2017,li2017,endo2018,cai2023}, and quantum error detection (QED), which discards runs whenever a stabilizer check or conserved symmetry flags a fault~\cite{self2024,bonet2018,cai2021}. Both approaches have improved noisy experiments~\cite{linke2017,urbanek2020,yamamoto2024,mcardle2019,kandala2019,kim2023}, and both consume extra physical resources.

Which strategy costs less in Hamiltonian simulation depends sensitively on the circuit and observable. PEC requires a shot overhead that grows exponentially with total circuit noise, a fundamental bottleneck of error mitigation~\cite{takagi2022,quek2024,takagi2023,tsubouchi2023}. QED avoids sign cancellation but adds encoding and check gates while discarding failed shots~\cite{xiong2020}. This tension is particularly sharp in the Iceberg code, which uses only two extra data qubits~\cite{self2024} yet can multiply the entangling-gate count depending on the Hamiltonian terms. Consequently, co-designing code compilation, check schedules, and low-overhead fault-tolerant gadgets has become an active focus~\cite{he2025,ginsberg2025,jin2026,chao2018,martiel2025,gerhard2026}.

Prior studies have compared the sampling overhead of encoded and unencoded mitigation~\cite{xiong2020} and combined error detection or correction with PEC to cancel residual logical errors~\cite{piveteau2021,lostaglio2021,suzuki2022,zhong2025,papic2026,yuan2026}. Notably, Kumar et~al.\ derived sampling-efficiency conditions and check-interval rules for hybrid QED--PEC~\cite{kumar2026}, and Fischer et~al.\ demonstrated logical error cancellation using syndrome-aware noise models~\cite{fischer2026}. Even so, three practical issues remain open for digital Hamiltonian simulation. First, lower sampling variance does not guarantee a smaller physical controlled-NOT (CNOT) budget at a fixed target error once silent bias from undetected faults is counted. Second, hybrid QED--PEC estimators divide by a signed sum of accepted shots that can hit zero or turn negative—breaking standard large-sample variance formulas—and their hardware cost depends on mid-circuit readout errors, early termination, and qubit routing. Third, benchmark comparisons usually rely on exact classical reference values, which are unavailable in the large-system regime where quantum hardware is actually needed.

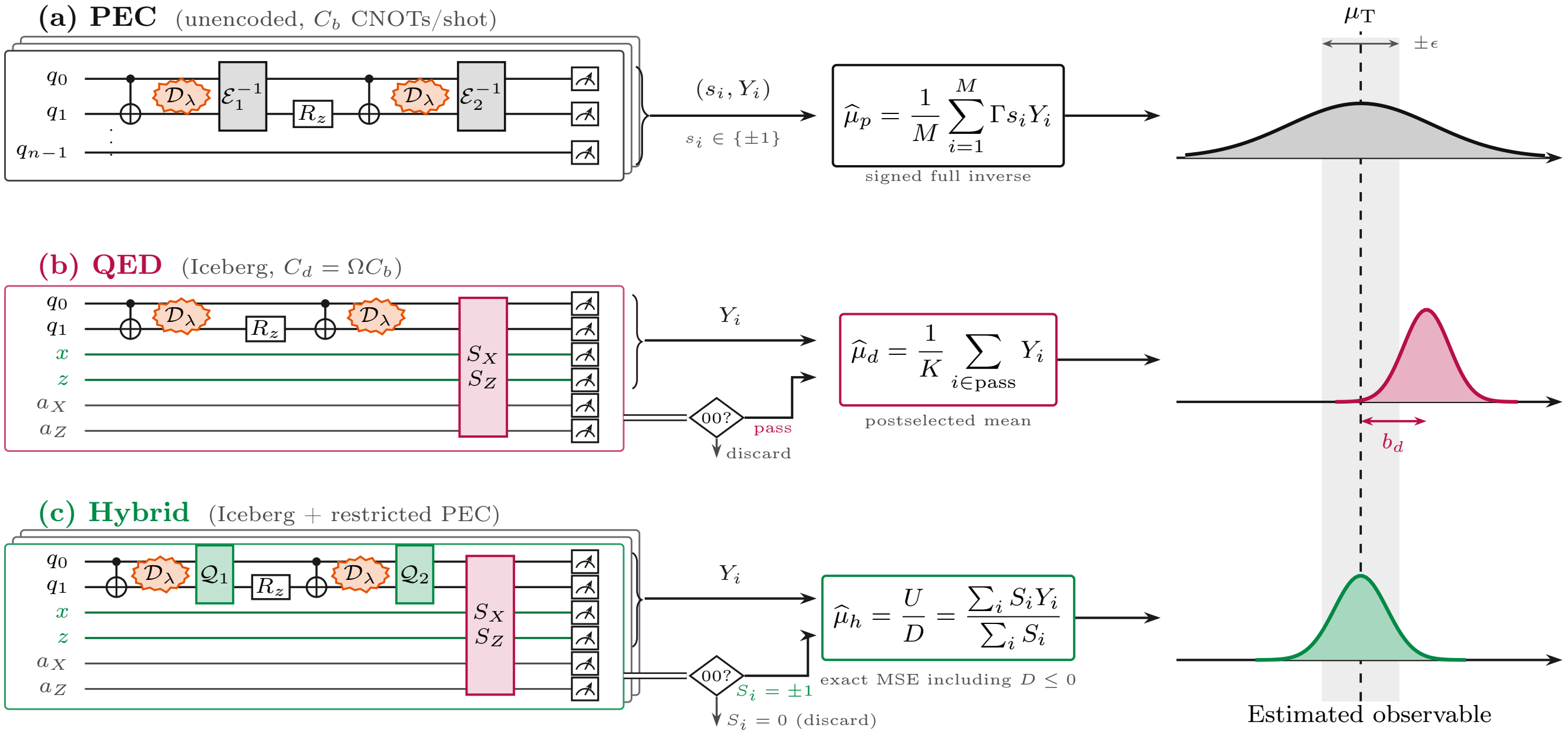
\begin{figure*}[t!]
\centering
\resizebox{0.98\textwidth}{!}{%
\begin{tikzpicture}[x=1cm, y=1cm]

\def\muTx{15.20}
\def\epsw{0.44}

\begin{scope}[on background layer]
  \fill[black!7] ({\muTx-\epsw}, 0.15) rectangle ({\muTx+\epsw}, 7.71);
\end{scope}
\draw[ink, dashed, line width=0.75pt] (\muTx, 0.15) -- (\muTx, 7.78);
\node[anchor=south, font=\footnotesize] at (\muTx, 7.76) {$\mu_{\mathrm{T}}$};
\draw[ink!75, {Stealth[length=1.2mm,width=0.9mm]}-{Stealth[length=1.2mm,width=0.9mm]}, line width=0.55pt]
  ({\muTx-\epsw}, 7.64) -- ({\muTx+\epsw}, 7.64);
\node[anchor=west, font=\tiny, color=slate] at ({\muTx+\epsw+0.04}, 7.64) {$\pm\epsilon$};

\begin{scope}[yshift=-6.4mm]
\node[anchor=west, font=\small, color=peccol] at (0.0, 8.56) {\textbf{(a) PEC} \;\scriptsize\color{slate}(unencoded, $C_b$ CNOTs/shot)};

\begin{scope}[on background layer]
  \draw[card] (-0.07, 6.88) rectangle (6.98, 8.36);
  \draw[card] (-0.16, 6.80) rectangle (6.89, 8.28);
  \draw[card, draw=peccol!80] (-0.25, 6.72) rectangle (6.80, 8.20);
\end{scope}

\node[anchor=east, font=\scriptsize] at (0.60, 7.88) {$q_0$};
\node[anchor=east, font=\scriptsize] at (0.60, 7.48) {$q_1$};
\node[anchor=east, font=\scriptsize] at (0.60, 7.04) {$q_{n-1}$};
\draw[qwire] (0.66, 7.88) -- (6.36, 7.88);
\draw[qwire] (0.66, 7.48) -- (6.36, 7.48);
\draw[qwire] (0.66, 7.04) -- (6.36, 7.04);
\node[font=\tiny] at (0.96, 7.26) {$\vdots$};

\qcnot{1.18}{7.88}{7.48}
\node[noise] at (1.76, 7.68) {$\mathcal{D}_\lambda$};
\node[pecop] at (2.46, 7.68) {$\mathcal{E}_1^{-1}$};
\node[gate, minimum width=0.44cm, minimum height=0.30cm] at (3.26, 7.48) {$R_z$};
\qcnot{3.90}{7.88}{7.48}
\node[noise] at (4.48, 7.68) {$\mathcal{D}_\lambda$};
\node[pecop] at (5.18, 7.68) {$\mathcal{E}_2^{-1}$};

\qmeter{6.36}{7.88}
\qmeter{6.36}{7.48}
\qmeter{6.36}{7.04}

\draw[decorate, decoration={brace, amplitude=4pt}, ink, line width=0.6pt]
  (6.94, 8.02) -- (6.94, 6.90);
\draw[flow] (7.10, 7.46) -- (9.00, 7.46)
  node[midway, above=1.5pt, font=\scriptsize] {$(s_i, Y_i)$}
  node[midway, below=1.5pt, font=\tiny, color=slate] {$s_i \in \{\pm 1\}$};

\node[estbox, draw=peccol] (estPEC) at (10.50, 7.46)
  {$\displaystyle \widehat{\mu}_p = \frac{1}{M}\sum_{i=1}^{M} \Gamma s_i Y_i$};
\node[anchor=north, font=\tiny, color=slate] at (10.50, 6.95) {signed full inverse};

\draw[flow] (estPEC.east) -- (12.92, 7.46);

\begin{scope}[shift={(0, 6.98)}]
  \draw[flow] (13.10, 0) -- (17.50, 0);
  \fill[peccol!20] plot[domain=13.20:17.30, samples=60]
    (\x, {0.64*exp(-(\x-\muTx)^2/(2*0.82^2))}) -- (17.30,0) -- (13.20,0) -- cycle;
  \draw[peccol, line width=1.15pt] plot[domain=13.20:17.30, samples=60]
    (\x, {0.62*exp(-(\x-\muTx)^2/(2*0.82^2))});
\end{scope}

\end{scope}

\begin{scope}[yshift=-3.2mm]
\node[anchor=west, font=\small, color=qedcol] at (0.0, 5.42) {\textbf{(b) QED} \;\scriptsize\color{slate}(Iceberg, $C_d = \Omega C_b$)};

\begin{scope}[on background layer]
  \draw[card, draw=qedcol!75] (-0.25, 3.32) rectangle (6.80, 5.20);
\end{scope}

\node[anchor=east, font=\scriptsize] at (0.60, 5.00) {$q_0$};
\node[anchor=east, font=\scriptsize] at (0.60, 4.71) {$q_1$};
\node[anchor=east, font=\scriptsize, color=hybcol] at (0.60, 4.42) {$x$};
\node[anchor=east, font=\scriptsize, color=hybcol] at (0.60, 4.13) {$z$};
\node[anchor=east, font=\scriptsize, color=slate] at (0.60, 3.84) {$a_X$};
\node[anchor=east, font=\scriptsize, color=slate] at (0.60, 3.55) {$a_Z$};

\draw[qwire] (0.66, 5.00) -- (6.36, 5.00);
\draw[qwire] (0.66, 4.71) -- (6.36, 4.71);
\draw[qwire, color=hybcol!85!black] (0.66, 4.42) -- (6.36, 4.42);
\draw[qwire, color=hybcol!85!black] (0.66, 4.13) -- (6.36, 4.13);
\draw[awire] (0.66, 3.84) -- (6.36, 3.84);
\draw[awire] (0.66, 3.55) -- (6.36, 3.55);

\qcnot{1.18}{5.00}{4.71}
\node[noise] at (1.76, 4.855) {$\mathcal{D}_\lambda$};
\node[gate, minimum width=0.44cm, minimum height=0.28cm] at (2.72, 4.71) {$R_z$};
\qcnot{3.40}{5.00}{4.71}
\node[noise] at (3.98, 4.855) {$\mathcal{D}_\lambda$};

\node[chkbox, minimum height=1.58cm] (chkQED) at (5.20, 4.275) {$S_X$\\$S_Z$};

\qmeter{6.36}{5.00}
\qmeter{6.36}{4.71}
\qmeter{6.36}{4.42}
\qmeter{6.36}{4.13}
\qmeter{6.36}{3.84}
\qmeter{6.36}{3.55}

\draw[decorate, decoration={brace, amplitude=3pt}, ink, line width=0.55pt]
  (6.90, 5.10) -- (6.90, 4.03);
\draw[flow] (7.04, 4.58) -- (9.00, 4.58)
  node[midway, above=1.5pt, font=\scriptsize] {$Y_i$};

\draw[cwire] (6.80, 3.70) -- (7.52, 3.70);
\node[dec] (decQED) at (7.86, 3.70) {$00?$};
\draw[flow] (decQED.east) -- (8.72, 3.70) |- (9.00, 4.16);
\node[anchor=north, font=\tiny, color=qedcol] at (8.5, 3.72) {pass};
\draw[sflow] (decQED.south) -- (7.86, 3.24);
\node[anchor=west, font=\tiny, color=slate] at (7.85, 3.30) {discard};

\node[estbox, draw=qedcol] (estQED) at (10.50, 4.36)
  {$\displaystyle \widehat{\mu}_d = \frac{1}{K}\sum_{i\in\mathrm{pass}} Y_i$};
\node[anchor=north, font=\tiny, color=slate] at (10.50, 3.85) {postselected mean};

\draw[flow] (estQED.east) -- (12.92, 4.36);

\begin{scope}[shift={(0, 3.88)}]
  \draw[flow] (13.10, 0) -- (17.50, 0);
  \fill[qedcol!32] plot[domain=14.91:16.99, samples=60]
    (\x, {1.05*exp(-(\x-15.95)^2/(2*0.26^2))}) -- (16.99,0) -- (14.91,0) -- cycle;
  \draw[qedcol, line width=1.2pt] plot[domain=14.91:16.99, samples=60]
    (\x, {1.05*exp(-(\x-15.95)^2/(2*0.26^2))});
  \draw[qedcol, {Stealth[length=1.4mm,width=1.0mm]}-{Stealth[length=1.4mm,width=1.0mm]}, line width=0.75pt]
    (\muTx, -0.22) -- (15.95, -0.22)
    node[midway, below=0.5pt, font=\scriptsize, color=qedcol] {$b_d$};
\end{scope}

\end{scope}

\node[anchor=west, font=\small, color=hybcol] at (0.0, 2.28) {\textbf{(c) Hybrid} \;\scriptsize\color{slate}(Iceberg + restricted PEC)};

\begin{scope}[on background layer]
  \draw[card] (-0.07, 0.22) rectangle (6.98, 2.10);
  \draw[card] (-0.16, 0.14) rectangle (6.89, 2.02);
  \draw[card, draw=hybcol!85] (-0.25, 0.06) rectangle (6.80, 1.94);
\end{scope}

\node[anchor=east, font=\scriptsize] at (0.60, 1.74) {$q_0$};
\node[anchor=east, font=\scriptsize] at (0.60, 1.45) {$q_1$};
\node[anchor=east, font=\scriptsize, color=hybcol] at (0.60, 1.16) {$x$};
\node[anchor=east, font=\scriptsize, color=hybcol] at (0.60, 0.87) {$z$};
\node[anchor=east, font=\scriptsize, color=slate] at (0.60, 0.58) {$a_X$};
\node[anchor=east, font=\scriptsize, color=slate] at (0.60, 0.29) {$a_Z$};

\draw[qwire] (0.66, 1.74) -- (6.36, 1.74);
\draw[qwire] (0.66, 1.45) -- (6.36, 1.45);
\draw[qwire, color=hybcol!85!black] (0.66, 1.16) -- (6.36, 1.16);
\draw[qwire, color=hybcol!85!black] (0.66, 0.87) -- (6.36, 0.87);
\draw[awire] (0.66, 0.58) -- (6.36, 0.58);
\draw[awire] (0.66, 0.29) -- (6.36, 0.29);

\qcnot{1.02}{1.74}{1.45}
\node[noise] at (1.52, 1.595) {$\mathcal{D}_\lambda$};
\node[hybop, minimum height=0.66cm] at (2.14, 1.595) {$\mathcal{Q}_1$};
\node[gate, minimum width=0.40cm, minimum height=0.26cm] at (2.78, 1.45) {$R_z$};
\qcnot{3.30}{1.74}{1.45}
\node[noise] at (3.80, 1.595) {$\mathcal{D}_\lambda$};
\node[hybop, minimum height=0.66cm] at (4.42, 1.595) {$\mathcal{Q}_2$};

\node[chkbox, minimum height=1.58cm] (chkHyb) at (5.28, 1.015) {$S_X$\\$S_Z$};

\qmeter{6.36}{1.74}
\qmeter{6.36}{1.45}
\qmeter{6.36}{1.16}
\qmeter{6.36}{0.87}
\qmeter{6.36}{0.58}
\qmeter{6.36}{0.29}

\draw[decorate, decoration={brace, amplitude=3pt}, ink, line width=0.55pt]
  (6.90, 1.84) -- (6.90, 0.77);
\draw[flow] (7.04, 1.32) -- (9.00, 1.32)
  node[midway, above=1.5pt, font=\scriptsize] {$Y_i$};

\draw[cwire] (6.80, 0.44) -- (7.52, 0.44);
\node[dec] (decHyb) at (7.86, 0.44) {$00?$};
\draw[flow] (decHyb.east) -- (8.90, 0.44) |- (9.00, 0.90);
\node[anchor=north, font=\tiny, color=hybcol] at (8.52, 0.45) {$S_i=\pm 1$};
\draw[sflow] (decHyb.south) -- (7.86, -0.14);
\node[anchor=west, font=\tiny, color=slate] at (7.85, -0.08) {$S_i=0$ (discard)};

\node[estbox, draw=hybcol] (estHyb) at (10.50, 1.10)
  {$\displaystyle \widehat{\mu}_h = \frac{U}{D} = \frac{\sum_i S_i Y_i}{\sum_i S_i}$};
\node[anchor=north, font=\tiny, color=slate] at (10.50, 0.58) {exact MSE including\ $D \le 0$};

\draw[flow] (estHyb.east) -- (12.92, 1.10);

\begin{scope}[shift={(0, 0.62)}]
  \draw[flow] (13.10, 0) -- (17.50, 0);
  \fill[hybcol!34] plot[domain=14.00:16.40, samples=60]
    (\x, {0.96*exp(-(\x-\muTx)^2/(2*0.30^2))}) -- (16.40,0) -- (14.00,0) -- cycle;
  \draw[hybcol, line width=1.2pt] plot[domain=14.00:16.40, samples=60]
    (\x, {0.96*exp(-(\x-\muTx)^2/(2*0.30^2))});
\end{scope}

\node[anchor=north, font=\footnotesize] at (15.30, 0.22) {Estimated observable};

\end{tikzpicture}%
}
\caption{Comparison of unencoded probabilistic error cancellation (PEC), Iceberg-code quantum error detection (QED), and their restricted hybrid at a shared physical CNOT budget $G$ ($M = \lfloor G/C \rfloor$ attempts) against the noiseless target $\mu_{\mathrm{T}}$ and accuracy bound $\pm\epsilon$.
\textbf{(a)}~Unencoded PEC samples local inverses $\mathcal{E}_l^{-1}$ (stacked circuit cards) to cancel all depolarizing faults $\mathcal{D}_\lambda$, yielding an unbiased estimator $\widehat{\mu}_p$ with large variance ($\propto \Gamma^2$).
\textbf{(b)}~Standalone QED encodes logical spins with parity qubits (e.g., $z$) and measures stabilizers $S_X, S_Z$ via ancillas $a_X, a_Z$, discarding nontrivial syndromes. While this reduces variance ($r < 1$), undetected faults leave a systematic bias $b_d$ that can exceed $\epsilon$.
\textbf{(c)}~The restricted hybrid applies local inverses $\mathcal{Q}_l$ only to undetected faults at each CNOT while postselecting on trivial syndromes ($S_i \in \{\pm 1\}$), suppressing bias without paying PEC overhead on detected errors. Also, the finite-sample accuracy of the signed ratio $\widehat{\mu}_h = U/D$ is evaluated exactly, including when $D \le 0$.}
\label{fig:protocol_overview}
\end{figure*}

Here we compare standalone QED, unencoded PEC, and hybrid QED-PEC by the total physical CNOTs required to reach a target root-mean-square error (RMSE), progressing from ideal Trotter circuits through noisy readout, sparse routing, and simulation-free accuracy certificates. At a fixed CNOT budget $G$ (Fig.~\ref{fig:protocol_overview}), unencoded PEC~(a) stays centered on the noiseless Trotter value $\mu_{\mathrm{T}}$ under exact noise but with higher variance; standalone QED~(b) lowers variance by discarding flagged runs yet retains bias from undetected faults; and the hybrid~(c) restricts PEC to undetected faults via signed postselection ($S_i \in \{0, \pm 1\}$), suppressing bias without costing extra to cancel errors that checks have already discarded.

\section{Setup}
\label{sec:setting}

Before comparing protocols, we define the shared accuracy metric, physical CNOT cost convention, Iceberg encoding, and the seven Hamiltonian models used throughout this study.

\subsection{Accuracy and CNOT cost}

Consider the unitary evolution generated by a Hamiltonian $H$ from an initial density matrix $\rho_0$ over time $t$ (with $\hbar=1$). For a Hermitian observable $O$ with operator norm $\|O\|_\infty\le1$, the exact continuous-time expectation value is
\begin{equation}
\mu_{\mathrm{ex}}(t)=\operatorname{Tr}\!\left[Oe^{-iHt}\rho_0e^{iHt}\right].
\label{eq:exacttarget}
\end{equation}
When the evolution is approximated by a Trotter circuit, we write $\mu_{\mathrm{T}}$ for its noiseless expectation value. Referencing an estimator to $\mu_{\mathrm{T}}$ isolates hardware noise and finite-shot fluctuations, whereas referencing to $\mu_{\mathrm{ex}}$ also includes Trotter error.

For an estimator $\widehat\mu$ and reference value $\mu$, the mean-squared error (MSE) decomposes into variance and squared bias:
\begin{equation}
\operatorname{MSE}(\widehat\mu;\mu)
=\operatorname{Var}(\widehat\mu)+\bigl(\mathbb E\widehat\mu-\mu\bigr)^2,
\label{eq:mse}
\end{equation}
where $\mathbb E$ averages over repeated experiments, and $\operatorname{RMSE}=\sqrt{\operatorname{MSE}}$. Our primary accuracy target is an absolute RMSE of $\epsilon=0.01$ for observables in $[-1,1]$ or probabilities in $[0,1]$. We write the asymptotic bias as $b=\mu_\infty-\mu$, where $\mu_\infty$ is the limiting mean as the number of attempts grows large.


We measure hardware cost by the total number of attempted physical CNOT gates, comparing an unencoded (bare) circuit against an encoded circuit implementing the same logical evolution. Let $C_b$ and $C_d$ be their CNOT counts per shot, where $C_d$ includes state preparation, Trotter evolution, and all scheduled check rounds. Their compiled gate-count ratio defines the encoding overhead:
\begin{equation}
\Om=\frac{C_d}{C_b}.
\label{eq:overhead}
\end{equation}
At $C$ CNOTs per shot, a total budget of $G$ CNOTs buys
\begin{equation}
M=\left\lfloor\frac{G}{C}\right\rfloor
\label{eq:attempts}
\end{equation}
independent shots per measurement basis (shared among commuting observables). All attempted CNOTs count toward $G$, including shots discarded by postselection. Sections~\ref{sec:stage1} and~\ref{sec:stage2} count the full circuit cost $C_d$ on every shot, whereas Section~\ref{sec:stage3} models early termination, counting only the gates executed before the first failed check. Single-qubit gates, Pauli frame updates, classical processing, readout latency, and noise calibration are excluded from $G$, though we separately quantify how much extra per-check cost the hybrid savings can tolerate in Section~\ref{sec:stage3}.

\subsection{Iceberg code and noise}

The Iceberg code encodes an even number $k_{\mathrm{log}}$ of logical qubits into $N=k_{\mathrm{log}}+2$ data qubits using two commuting global stabilizers~\cite{self2024},
\begin{equation}
S_X=X^{\otimes N},\qquad S_Z=Z^{\otimes N},
\end{equation}
where $X$ and $Z$ are single-qubit Pauli operators. To simulate $n$ spins, we set $k_{\mathrm{log}}=2\lceil n/2\rceil$ and $N=k_{\mathrm{log}}+2$; when $n$ is odd, the unused logical qubit is initialized in $|0\rangle$ and acts trivially. Denoting the two parity qubits by $x$ and $z$, logical Pauli operators are $\overline X_j=X_jX_x$ and $\overline Z_j=Z_jZ_z$ for site $j=0,\ldots,n-1$.

For each encoded Pauli rotation, the compiler picks the lowest-weight representative among products with $\id$, $S_X$, $S_Z$, and $S_XS_Z$, decomposing a rotation of physical weight $w$ into $2(w-1)$ CNOTs. Both bare and encoded circuits compile Pauli rotations individually, without merging multi-term bond unitaries via Cartan decomposition. A one-body logical $X$ or $Z$ rotation needs no CNOT in the bare circuit but two in the code, because $\overline X_j$ and $\overline Z_j$ have weight two. By contrast, pair couplings can keep their weight, since $\overline X_i\overline X_j=X_iX_j$ and $\overline Z_i\overline Z_j=Z_iZ_j$, and long Pauli strings can even become shorter after multiplying by a stabilizer. Flagged preparation uses $N+1$ CNOTs, and each full syndrome round measures both stabilizers using two ancillas and $2N$ CNOTs (Appendix~\ref{app:models}). Each Pauli rotation uses a staircase CNOT ladder over its ordered support, followed by an $R_Z$ rotation on the final qubit and the reversed ladder.

In our baseline noise model, every CNOT is followed by independent two-qubit depolarizing noise on its control and target qubits. On a two-qubit state $\rho$,
\begin{equation}
\mathcal{D}_\lambda(\rho)=(1-\lambda)\rho+\lambda I_4/4,
\label{eq:depol}
\end{equation}
where $I_4$ is the two-qubit identity and $\lambda$ is the depolarizing parameter (acting trivially on all other qubits). Equivalently, $\mathcal{D}_\lambda$ leaves the pair untouched with probability $1-15\lambda/16$ and applies each of the 15 nonidentity two-qubit Paulis with probability $\lambda/16$, giving mean gate infidelity $\delta=3\lambda/4$. We define the bare depolarizing exposure as
\begin{equation}
\Lam=\lambda C_b,
\label{eq:exposure}
\end{equation}
so a bare shot suffers $15\Lam/16$ gate faults on average. We also test dephasing, correlated $ZZ$, amplitude damping, and thermal relaxation ($T_2/T_1=0.8$ with scheduled idles), matching all channels at the same local CNOT infidelity $\delta$ (Appendix~\ref{app:nonpauli}).

\subsection{Hamiltonian models}

To see how compilation overhead shapes the QED--PEC comparison, we simulate seven one-dimensional models spanning free-fermion, Bethe-ansatz integrable, and chaotic dynamics~\cite{banuls2011,kim2014,smacchia2011,doherty2009} (Table~\ref{tab:overhead}). On an $n$-site chain, $X_j,Y_j,Z_j$ act on site $j=0,\ldots,n-1$; all spin chains use open boundaries, while the fermion ring is periodic.

\textit{Interacting and staggered spin chains.} The anisotropic Heisenberg (XXZ) Hamiltonian is
\begin{equation}
H_{\mathrm{XXZ}}=\sum_{j=0}^{n-2}
\left(X_jX_{j+1}+Y_jY_{j+1}+0.8Z_jZ_{j+1}\right),
\end{equation}
which contains only weight-two bond terms and therefore compiles into Iceberg with almost no extra rotation CNOTs ($\Om\approx1.1\text{--}1.2$). Adding a staggered longitudinal field gives $H_{\mathrm{XXZ\text{-}s}}=H_{\mathrm{XXZ}}+0.5\sum_{j=0}^{n-1}(-1)^jZ_j$, while omitting the $ZZ$ coupling from $H_{\mathrm{XXZ\text{-}s}}$ yields the staggered-field XY model ($H_{\mathrm{XY\text{-}s}}$). These three chains start in the alternating N\'eel state $|0101\cdots\rangle$.

\textit{Ising and cluster chains.} The transverse-field Ising model (TFIM) and nonintegrable mixed-field Ising model (MFIM) are
\begin{align}
H_{\mathrm{TFIM}}&=-\sum_{j=0}^{n-2}X_jX_{j+1}
-0.5\sum_{j=0}^{n-1}Z_j,\\
H_{\mathrm{MFIM}}&=-\sum_{j=0}^{n-2}Z_jZ_{j+1}
-0.9045\sum_{j=0}^{n-1}X_j-0.809\sum_{j=0}^{n-1}Z_j,
\end{align}
and the cluster chain is
\begin{equation}
H_{\mathrm C}=-\sum_{j=1}^{n-2}X_{j-1}Z_jX_{j+1}
-0.5\sum_{j=0}^{n-1}Z_j.
\end{equation}
All three start in $|0\cdots0\rangle$. Because every single-site field gains two CNOTs under Iceberg encoding (and each three-body cluster term becomes weight four), these models carry much higher gate overheads ($\Om\approx2.4\text{--}4.7$).


\textit{Spinless fermion ring.} Under the Jordan--Wigner transformation~\cite{jordan1928}, a periodic chain with unit hopping and nearest-neighbor repulsion maps to
\begin{align}
H_{\mathrm{F}}&=\sum_{j=0}^{n-2}\left[
-\frac12(X_jX_{j+1}+Y_jY_{j+1})
+\frac14Z_jZ_{j+1}\right]+H_{\mathrm{b}},\\
H_{\mathrm{b}}&=-\frac12\left[
X_0\left(\prod_{j=1}^{n-2}Z_j\right)X_{n-1}
+Y_0\left(\prod_{j=1}^{n-2}Z_j\right)Y_{n-1}
\right]\nonumber\\
&\hspace{1.6cm}+\frac14Z_0Z_{n-1},
\end{align}
initialized in $|0101\cdots\rangle$. Because multiplying $H_{\mathrm{b}}$ by $S_Z$ cancels the long interior $Z$ strings down to weight four, the encoded circuit actually uses fewer CNOTs than the bare circuit once $n\ge 5$ ($\Om<1$). Appendix~\ref{app:models} lists all observables and parameter grids.

\begin{table}[t]
\caption{Iceberg encoding overhead $\Om=C_d/C_b$ at final time $t=5$ for $n=3$ to $8$ sites (symmetric second-order Trotter steps of $0.1$, full checks every five steps).}
\label{tab:overhead}
\centering
\footnotesize
\setlength{\tabcolsep}{4pt}
\begin{tabular}{@{}lrrrrrr@{}}
\toprule
Model & $n=3$ & $4$ & $5$ & $6$ & $7$ & $8$\\
\midrule
XXZ & 1.210 & 1.139 & 1.139 & 1.111 & 1.116 & 1.099\\
XXZ-s & 1.481 & 1.357 & 1.377 & 1.325 & 1.343 & 1.311\\
XY-s & 1.722 & 1.535 & 1.566 & 1.488 & 1.514 & 1.467\\
TFIM & 3.165 & 2.783 & 2.697 & 2.562 & 2.542 & 2.467\\
MFIM & 4.665 & 4.117 & 3.947 & 3.762 & 3.708 & 3.610\\
Cluster & 3.665 & 2.837 & 2.632 & 2.476 & 2.425 & 2.356\\
Fermion ring & 1.233 & 1.066 & 0.989 & 0.928 & 0.903 & 0.870\\
\bottomrule
\end{tabular}
\par\smallskip
\raggedright\footnotesize
All chains except the fermion ring have open boundaries. Initial states are $|0101\cdots\rangle$ for XXZ, XXZ-s, XY-s, and the fermion ring, and $|0\cdots0\rangle$ otherwise.
\end{table}
\section{Variance crossover and bias limit}
\label{sec:stage1}

We start with the simplest question: at a shared CNOT budget, when does Iceberg error detection achieve lower sampling variance than unencoded PEC, and does that variance advantage actually lower the cost of an accurate simulation?

\subsection{Crossover law}

Detection adds gates and discards shots, whereas PEC increases variance through signed inverse-channel weights. We first compare their sampling variances without assuming either estimator is unbiased.

For QED, let $a>0$ be the probability that an attempt passes all checks, and let $\sigma_d^2$ be the variance of the measured observable outcome $Y$ conditioned on acceptance. Over $M$ attempts, the accepted count $K$ is binomial with parameters $(M,a)$. Setting the estimate to zero when $K=0$ (an event of probability $(1-a)^M$ that vanishes exponentially in $M$), when many attempts pass we obtain
\begin{equation}
\operatorname{Var}(\widehat\mu_d)
\simeq\frac{\sigma_d^2}{Ma}
\simeq\frac{C_d\sigma_d^2}{Ga}.
\label{eq:detvar}
\end{equation}

In unencoded PEC, each local Pauli noise channel $\mathcal{E}$ after a bare CNOT is inverted gate-by-gate as $\mathcal{E}^{-1}=\sum_P c_P\mathcal{P}_P$, where $\mathcal{P}_P(\rho)=P\rho P$ and $\gamma=\sum_P|c_P|$ is the single-gate sampling overhead. Sampling Pauli correction $P$ with probability $|c_P|/\gamma$ and tracking its sign $\operatorname{sgn}(c_P)$ yields a total circuit overhead $\Gamma=\prod_\ell\gamma_\ell$. With net sign $s_i\in\{\pm1\}$ on shot $i$, the PEC estimator is
\begin{equation}
\widehat{\mu}_p=\frac1M\sum_{i=1}^M\Gamma s_iY_i.
\label{eq:pecmean}
\end{equation}
When the noise model is exact, $\mathbb{E}[\widehat{\mu}_p]=\mu_{\mathrm{T}}$, and since $s_i^2=1$, the single-shot variance is
\begin{equation}
\operatorname{Var}(\Gamma sY)=\Gamma^2\mathbb{E}[Y^2]-\mu_{\mathrm{T}}^2\equiv\Gamma^2v_p,
\label{eq:pecvarsingle}
\end{equation}
where $\mathbb{E}[Y^2]$ averages over the noisy circuit with sampled Pauli corrections (under miscalibration, $\mu_{\mathrm{T}}$ is replaced by $\mathbb{E}[\widehat{\mu}_p]$).

Writing $V_d=C_d\sigma_d^2/a$ and $V_p=C_b\Gamma^2v_p$ for the coefficients of $1/G$ in the large-budget variances, the QED-to-PEC variance ratio at equal budget $G$ is
\begin{equation}
r\equiv\frac{V_d}{V_p}=\frac{\Om\nu}{a\Gamma^2},\qquad
\nu\equiv\frac{\sigma_d^2}{v_p}.
\label{eq:ratio}
\end{equation}
Here $\nu$ accounts for the observable's second moment (computed directly from bitstring outcomes so correlations in averaged observables are preserved; ratios with zero reference variance are excluded). Thus $r<1$ means QED has lower asymptotic sampling variance than PEC at the same CNOT budget.

To predict where $r=1$ from compiled gate counts alone, consider an interval with $g$ depolarizing data-qubit CNOTs followed by an ideal full Iceberg check. Assuming that ideal backward propagation through the interval returns each checked stabilizer to itself and that every transported nonidentity stabilizer ($S_X$, $S_Z$, and $S_XS_Z$) acts nontrivially on each affected qubit pair, exactly 12 of the 15 nonidentity two-qubit Paulis at any location anticommute with at least one transported stabilizer (for example, the three undetected faults are $XX,YY,ZZ$ at a check boundary, whereas conjugation through a CNOT maps them to $XI,IZ,XZ$). Averaging over the codespace projector then gives the passing probability (Appendix~\ref{app:statistics})
\begin{equation}
P_{\mathrm{acc}}(g)=\frac{1+3(1-\lambda)^g}{4}
=1-\frac34\lambda g+O(\lambda^2g^2).
\label{eq:fullaccept}
\end{equation}
Multiplying across weak-noise intervals yields
\begin{equation}
\log a=-\frac34\lambda\sum_j g_j+O\!\left(\lambda^2\sum_j g_j^2\right),
\label{eq:logaccept}
\end{equation}
with coefficient $1/2$ for an interval checked by only one stabilizer. Approximating $\sum_j g_j$ by the full encoded count $C_d$ gives $a\simeq e^{-3\lambda C_d/4}$. Meanwhile, inverting the two-qubit depolarizing channel yields (Appendix~\ref{app:statistics})
\begin{equation}
\gamma=\frac{16+14\lambda}{16(1-\lambda)},\qquad
\log\Gamma^2=\frac{15}{4}\lambda C_b+O(C_b\lambda^2).
\label{eq:gamma}
\end{equation}
Substituting both expressions into Eq.~\eqref{eq:ratio} gives
\begin{equation}
\log r\simeq\log\Om+\log\nu-\frac{15-3\Om}{4}\Lam.
\label{eq:logratio}
\end{equation}
Setting $r=1$ with $\nu\simeq1$ yields the parameter-free crossover exposure
\begin{equation}
\Lam_*\simeq\frac{4\log\Om}{15-3\Om},\qquad 1<\Om<5.
\label{eq:crossover}
\end{equation}
The local channel and syndrome coefficients do not depend on code size, while gate counts, check intervals, and measurement variances remain circuit dependent. More generally, for any weak Pauli channel with total nonidentity fault probability $p_{\mathrm{err}}$ and ideal detectable fraction $f_{\mathrm{det}}>0$, the inverse norm satisfies $\log\Gamma^2=4p_{\mathrm{err}}C_b+O(p_{\mathrm{err}}^2 C_b)$ and $\log a\simeq -f_{\mathrm{det}}p_{\mathrm{err}}C_d$, giving $r\simeq\Om e^{-(4-f_{\mathrm{det}}\Om)p_{\mathrm{err}}C_b}$ and a first-order overhead ceiling $\Om_{\max}=4/f_{\mathrm{det}}$ (Appendix~\ref{app:statistics}). For two-qubit depolarizing noise in Iceberg ($f_{\mathrm{det}}=4/5$), $\Om_{\max}=5$ marks the upper boundary of this weak-noise approximation, while $\Om\le1$ favors QED even at zero noise.

\subsection{Crossover tests and residual bias}

\begin{figure*}[t]
\centering
\includegraphics[width=0.90\textwidth]{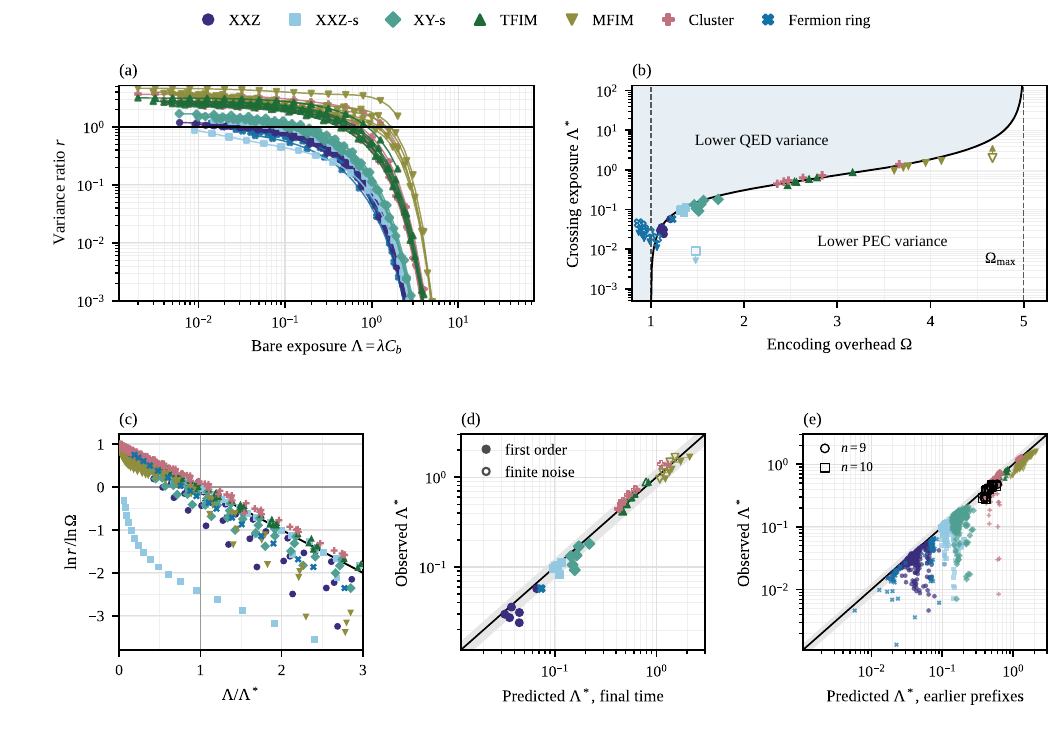}
\caption{Variance comparison for QED and PEC. (a) Geometric-mean variance ratios $r$ for 42 circuits at evolution time $t=5$. (b) Analytical crossover boundary Eq.~\eqref{eq:crossover} and measured crossovers. (c) Rescaled curves. (d,e) Predicted versus measured crossover exposures at the final time and earlier prefixes, with $\pm25\%$ bands. Arrows mark crossings outside the sampled range, and open symbols in (e) denote nine- and ten-spin TFIM tests at $t=1$.}
\label{fig:crossover}
\end{figure*}

We test Eq.~\eqref{eq:crossover} across 42 density-matrix simulations of the seven Hamiltonians at $n=3$ to $8$ logical spins, evolved to $t=5$ using symmetric second-order Trotter steps of $0.1$~\cite{strang1968,suzuki1991,childs2021} with a full syndrome round every five steps across 31 depolarizing strengths (plus shorter nine- and ten-spin TFIM prefixes at $t=1$). Figure~\ref{fig:crossover} confirms that the compiled overhead $\Om$ governs the crossover: XXZ and the fermion ring cross over at low noise, whereas local fields push TFIM, MFIM, and cluster circuits to much higher exposures.

Of the 42 final-time circuits, 35 cross $r=1$ inside the noise grid (six already favor QED at the weakest sampled noise, and one crosses above the grid). Across the 35 resolved cases, Eq.~\eqref{eq:crossover} predicts $\Lam_*$ with a median relative error of 13.2\% (95\% Hamiltonian-group bootstrap interval 5.7--17.4\%~\cite{efron1979}; 11.8\% normalized by observed exposure; median fold error 1.13). Retaining the exact finite-noise acceptance~\eqref{eq:fullaccept} and PEC norm~\eqref{eq:gamma} reduces the median error to 10.0\%, and both parameter-free formulas classify 40 of the 42 grid statuses correctly. By comparison, omitting postselection losses gives 41.7\% median error, and fitting a constant exposure from the other Hamiltonians gives 95.2\% (Appendix~\ref{app:statistics}).

An estimator can have a low statistical variance and still converge to the wrong mean. To see how residual bias changes the resource comparison between QED and unencoded PEC, note that unencoded PEC has constant finite-sample bias and unsigned QED's finite-$M$ bias shift decays exponentially in $M$ (Appendix~\ref{app:statistics}). Both therefore satisfy $\operatorname{MSE}\simeq b^2+V/G$ at large budget $G$. Reaching $\operatorname{MSE}\le\epsilon^2$ requires $V/G\le\epsilon^2-b^2$, which is possible only if $|b|<\epsilon$, and rearranging $V/G\le\epsilon^2-b^2$ gives the required budget
\begin{equation}
G\gtrsim\frac{V}{\epsilon^2-b^2}.
\label{eq:accuracycost}
\end{equation}
Whenever $|b|\ge\epsilon$, additional sampling cannot bring the large-sample RMSE below $\epsilon$. For QED and unencoded PEC biases $b_d,b_p$ with $|b_d|,|b_p|<\epsilon$, QED lowers the large-sample CNOT cost only when
\begin{equation}
r<\frac{\epsilon^2-b_d^2}{\epsilon^2-b_p^2},
\label{eq:accuracycriterion}
\end{equation}
which reduces to
\begin{equation}
r<1-(b_d/\epsilon)^2
\label{eq:unbiasedcriterion}
\end{equation}
for unbiased PEC referenced to the noiseless circuit ($b_p=0$). A variance advantage $r<1$ is therefore necessary but not sufficient. For example, at $\epsilon=0.01$, a bias of $|b_d|=0.008$ consumes 64\% of the MSE budget, forcing QED to achieve $r<0.36$ instead of $r<1$. Note that Eqs.~\eqref{eq:accuracycost}--\eqref{eq:unbiasedcriterion} apply to QED and unencoded PEC: for a hybrid ratio estimator, a finite-budget bias of the form $b+b_1/G$ produces a $1/G$ MSE coefficient of $V+2bb_1$ (Appendix~\ref{app:statistics}), so $V$ alone is insufficient and we use exact finite-sample MSE in Section~\ref{sec:stage2}.

\begin{figure*}[t]
\centering
\includegraphics[width=0.92\textwidth]{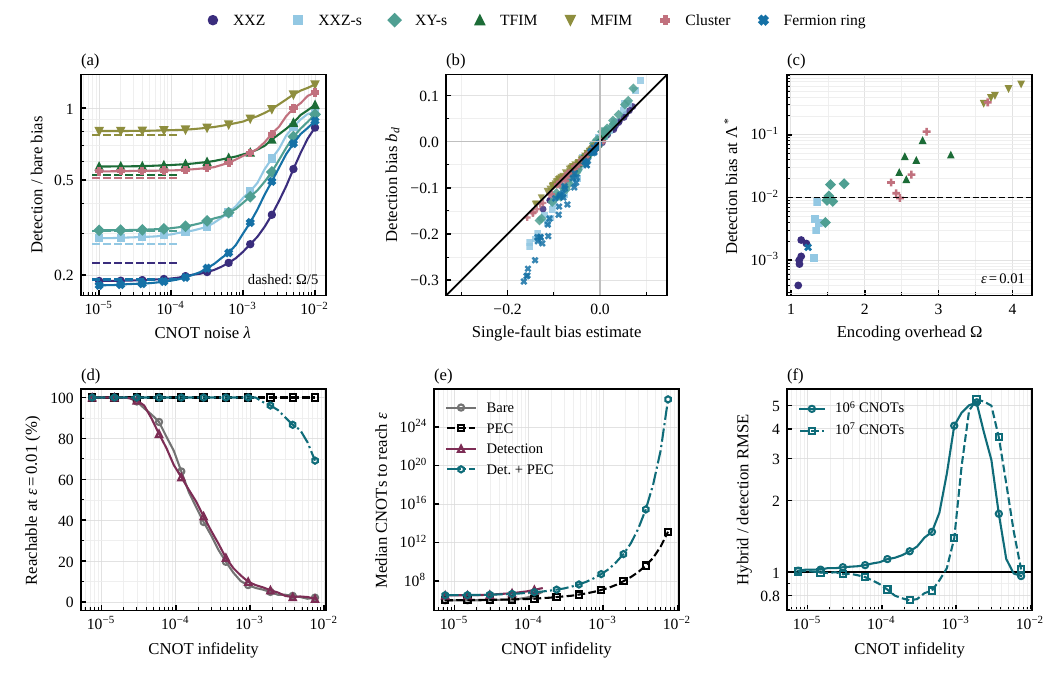}
\caption{Bias and accuracy relative to the noiseless circuit. (a,b) Bias suppression and the single-fault $\Om/5$ estimate. (c) Median absolute QED bias across observables at each circuit's variance crossover. (d,e) Fraction below bias 0.01 and median asymptotic CNOT cost (360 observable estimates per strength). (f) Full-hybrid RMSE relative to QED (512 Monte Carlo trials per condition).}
\label{fig:bias}
\end{figure*}

Figure~\ref{fig:bias} shows how sharply this bias constraint limits standalone QED. Because an ideal full check misses one fifth of single-gate nonidentity faults at each location (three undetected Paulis fixed by the transported stabilizers), counting surviving fault locations gives a leading QED-to-bare bias ratio of roughly $\Om/5$ [Fig.~\ref{fig:bias}(a,b)]. Interpolating the median absolute QED bias across observables to each circuit's variance crossover reveals that 19 of the 35 circuits already exceed 0.01 (overall median 0.0117) [Fig.~\ref{fig:bias}(c)]. Across 360 observable estimates per strength pooled over all five noise channels (72 per channel on three- to six-spin TFIM and MFIM), the fraction with QED bias below 0.01 falls from 75.3\% at $\delta=7.5\times10^{-5}$ to 13.1\% at $\delta=7.5\times10^{-4}$ [Fig.~\ref{fig:bias}(d)]. Simply applying a full PEC inverse to the entire encoded evolution removes this bias, but at $\delta=7.5\times10^{-4}$ it drives the median asymptotic target cost to $1.93\times10^8$ CNOTs versus $7.56\times10^6$ for unencoded PEC [Fig.~\ref{fig:bias}(e,f)].

\subsection{Other channels, codes, and ideal checks}

This bias bottleneck is not specific to depolarizing noise, the Iceberg code, or noisy check circuits (Fig.~\ref{fig:noise} in Appendix~\ref{app:supplementary}). Across all five noise channels at matched CNOT infidelity $\delta=7.5\times10^{-4}$, QED remains bias-limited; under amplitude damping, for instance, QED achieves a strong variance ratio ($r=0.377$) but leaves a median bias of 0.0281, nearly triple our 0.01 target. Under thermal relaxation, using our combined reset-and-Pauli inverse (Appendix~\ref{app:nonpauli}) instead of a naive product inverse cuts unencoded PEC's median target cost from $2.35\times10^7$ to $1.50\times10^7$ CNOTs, pushing the variance crossover to roughly twice the gate infidelity ($\delta=1.88\times10^{-3}$ versus $9.44\times10^{-4}$) without helping QED's bias.

Alternative detection codes face a similar trade-off. On two-spin TFIM ($t=1$, $\delta=7.5\times10^{-4}$), replacing Iceberg with the five-qubit code~\cite{knill2005,chien2023,laflamme1996} trims median bias slightly from 0.00179 to 0.00144, but its heavier circuits quadruple the variance cost relative to PEC (from $3.59\times$ to $14.6\times$). Finally, even when state preparation and all check rounds are made completely noiseless on the four-spin XXZ and fermion-ring circuits of Section~\ref{sec:stage2}, undetected evolution faults alone still leave QED biases of 0.0465 and 0.0273 (within 0.00856 and 0.00331 of noisy-gadget QED; Eq.~\eqref{eq:clean_bound} in Appendix~\ref{app:hardware}). Standalone detection therefore cannot reach high accuracy without canceling silent logical faults.
\section{Hybrid detection and cancellation}
\label{sec:stage2}

Because standalone QED stalls on silent evolution faults while unencoded PEC pays an exponential overhead for all faults, a natural compromise is a hybrid protocol: use checks to discard detectable faults and apply PEC only to the remaining undetected faults.

\subsection{Signed postselection and local inverses}

In a hybrid protocol, each attempt $i$ combines syndrome postselection with signed PEC sampling~\cite{papic2026,fischer2026}. Let $S_i=0$ if any check fails, and let $S_i=\pm1$ be the sampled PEC sign product if the attempt passes. Given the measured observable outcome $Y_i$, we accumulate the signed sums
\begin{equation}
U=\sum_{i=1}^M S_iY_i,\qquad D=\sum_{i=1}^M S_i,
\end{equation}
and form the ratio estimator
\begin{equation}
\widehat\mu_h=
\begin{cases}
U/D,&D\ne0,\\
0,&D=0.
\end{cases}
\label{eq:hybridestimate}
\end{equation}
Any circuit-wide quasiprobability norm cancels between $U$ and $D$. However, positive and negative signs can cancel even when runs are accepted, yielding $D=0$ or $D<0$. Asymptotic ratio variances neglect both $D\le0$ events and finite-budget ratio bias, which already changes the lowest-RMSE method in 38 of 1,344 tested cases in Appendix~\ref{app:supplementary}. We therefore keep every zero and negative denominator and compute the exact finite-sample MSE of Eq.~\eqref{eq:hybridestimate} directly from the joint single-attempt probabilities of acceptance, sign, and outcome using Laurent generating polynomials and fast Fourier transforms (Appendix~\ref{app:hybrid}).

We compare three inverse constructions on identical encoded circuits, leaving preparation and syndrome-extraction noise uncorrected in all cases. The \textit{full inverse} cancels all characterized evolution CNOT noise (and evolution idles where present), serving as a reference. The \textit{conditional inverse} inverts only the local Pauli channel restricted to faults that yield a trivial syndrome over the ideal remainder of the checking interval, avoiding the variance cost of canceling faults that checks already discard. The \textit{generator inverse} applies a first-order truncation of the postselected noise model of Fischer et~al.~\cite{fischer2026}, reversing only the nonnegative Pauli-Lindblad generators~\cite{lindblad1976,vandenberg2023} of individually undetected faults (omitting second-order pairs of detected faults whose syndromes cancel).

Across 90 benchmarks and 336 controlled single-parameter scans at $G=10^6$ (Figs.~\ref{fig:budgets}--\ref{fig:cadence} and~\ref{fig:biasvariance}--\ref{fig:denominators} in Appendix~\ref{app:supplementary}), restricting the inverse consistently improves over the full hybrid as circuit depth grows: at $\delta=7.5\times10^{-4}$, the conditional-to-full RMSE ratio drops from 0.97--0.98 at four Trotter steps to 0.79--0.86 at 32 steps, with much weaker dependence on check interval (though correlated $ZZ$ noise at large infidelity and miscalibration can push the ratio above one).

\subsection{Exact-evolution benchmarks}

To measure end-to-end simulation accuracy, including Trotter error, we benchmark three- and four-spin XXZ and fermion-ring circuits against a four-spin TFIM control at $t=2$, computing exact continuous-time expectations $\mu_{\mathrm{ex}}$ by direct diagonalization. Before adding gate noise, we increase the Trotter step count until all four observables (staggered or mean $Z$ polarization, nearest-neighbor $ZZ$ and $XX$ correlators, and return probability; Appendix~\ref{app:models}) agree with $\mu_{\mathrm{ex}}$ within $10^{-3}$ at two successive depths. Selecting the smaller converged depth gives 64 and 128 steps for three- and four-spin XXZ, 32 steps for the fermion rings, and 64 steps for TFIM (maximum Trotter error $7.14\times10^{-4}$), and all RMSE values below are referenced directly to $\mu_{\mathrm{ex}}$.

\begin{figure*}[t]
\centering
\includegraphics[width=0.92\textwidth]{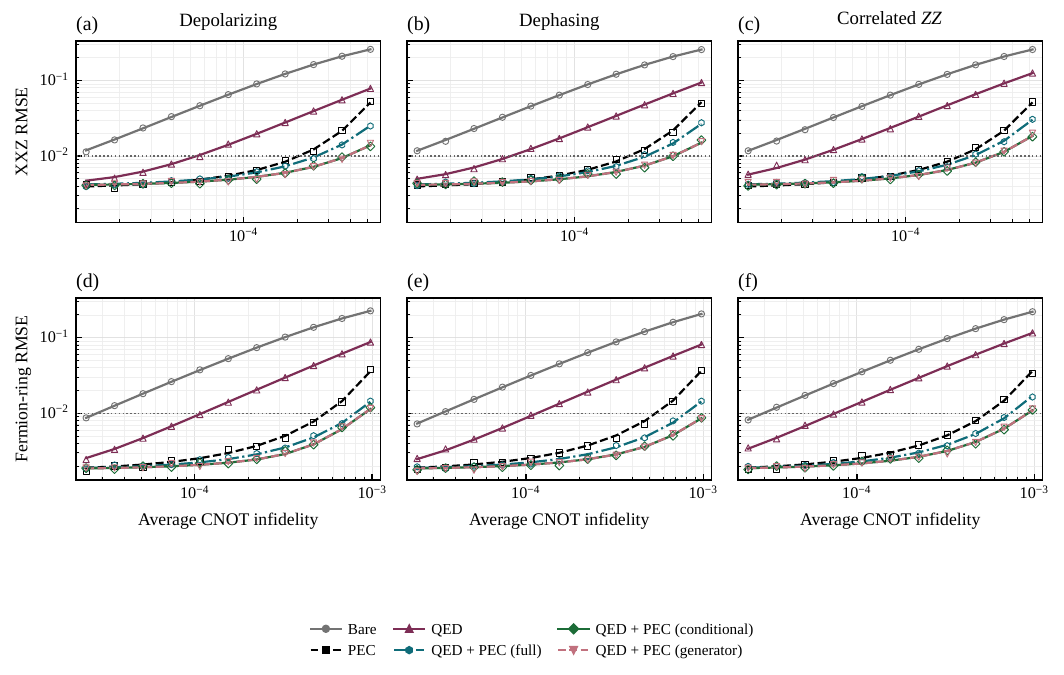}
\caption{RMSE relative to exact evolution for four-spin XXZ and the fermion ring at $t=2$, with checks every four steps and $G=10^8$. Columns show the three Pauli channels. Lines give exact calculated finite-sample RMSE, open markers show 256 Monte Carlo trials per strength, and the horizontal line marks RMSE 0.01.}
\label{fig:exact}
\end{figure*}

Figure~\ref{fig:exact} shows the four-spin XXZ and fermion-ring errors at $G=10^8$ across three Pauli channels (depolarizing, dephasing, and correlated $ZZ$). As noise increases, QED hits its bias limit while PEC suffers rising sampling variance. The conditional and generator hybrids yield nearly identical RMSE curves and achieve lower RMSE than both standalone QED and unencoded PEC at 57 of the 66 plotted conditions; the only exception is the three lowest-noise points in each XXZ panel, where unencoded PEC achieves lower RMSE than either hybrid.

\begin{figure*}[t]
\centering
\includegraphics[width=0.92\textwidth]{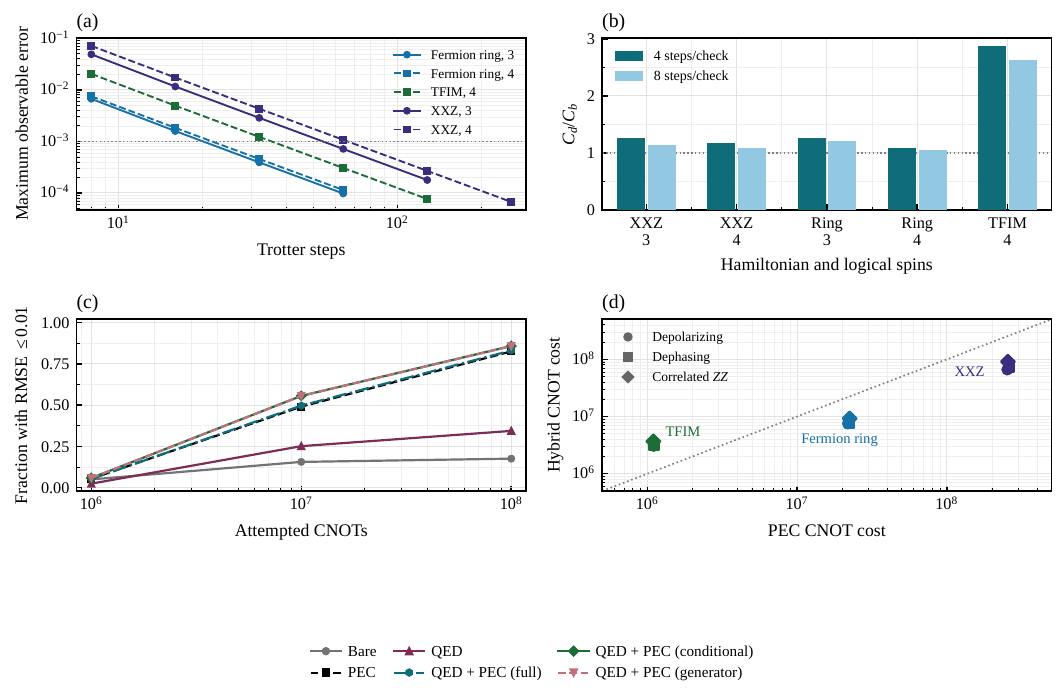}
\caption{Exact-evolution accuracy and resource costs. (a) Noiseless Trotter convergence. (b) Encoded-to-unencoded CNOT overhead for two check intervals. (c) Fraction of conditions reaching total RMSE 0.01 at nominal calibration (equal weight per Hamiltonian--width family). (d) Generator-hybrid versus PEC CNOT cost at $\delta=3\times10^{-4}$ and RMSE 0.01; points below the diagonal favor the hybrid.}
\label{fig:resources}
\end{figure*}

At depolarizing CNOT infidelity $\delta=3\times10^{-4}$, standalone QED leaves absolute staggered-polarization biases of 0.0466 (XXZ) and 0.0274 (fermion ring). The generator hybrid suppresses these absolute biases to 0.00117 and 0.000418, bringing total RMSE 0.01 within reach at the budgets in Table~\ref{tab:costs}. Figure~\ref{fig:resources} explains the sharp split between models: with checks every four steps, encoding increases per-attempt CNOT count by only 17\% for XXZ (2,316 to 2,707) and 8\% for the fermion ring (1,228 to 1,331), yielding net PEC-to-hybrid savings of $3.8\times$ and $2.9\times$ under depolarizing noise ($2.8\text{--}3.8\times$ and $2.4\text{--}2.9\times$ across all three Pauli channels). By contrast, encoding nearly triples TFIM's gate count (384 to 1,103 CNOTs per attempt), while unencoded TFIM already has low enough bias at this noise level; the hybrid therefore costs more than PEC and bare execution under all three channels.

\begin{table}[t]
\caption{CNOT budgets yielding total RMSE 0.01 against exact evolution, in millions per setting (four spins, $t=2$, depolarizing infidelity $3\times10^{-4}$, checks every four steps). A dash indicates asymptotic absolute bias at or above 0.01.}
\label{tab:costs}
\centering
\small
\begin{tabular}{@{}lrrrr@{}}
\toprule
Model & Bare & QED & PEC & Hybrid\textsuperscript{*}\\
\midrule
XXZ & --- & --- & 253 & 66.2\\
Fermion ring & --- & --- & 21.8 & 7.55\\
TFIM & 0.946 & 4.80 & 1.10 & 3.06\\
\bottomrule
\end{tabular}
\par\smallskip
\raggedright\footnotesize
\textsuperscript{*}QED with the generator PEC inverse. Measured observable is staggered $Z$ polarization for XXZ and the fermion ring, and mean $Z$ polarization for TFIM.
\end{table}

Because these circuits have different gate counts, they accumulate different total noise at fixed gate infidelity $\delta$. Comparing them instead at matched bare infidelity sums $\delta C_b\in[0.03,1.2]$ (note $\delta C_b=3\Lam/4$ for depolarizing noise) at $G=10^8$, the generator hybrid beats PEC at 24 of 33 channel--noise points for XXZ and all 33 for the fermion ring, whereas PEC wins all 33 for TFIM. (Fischer et~al.~\cite{fischer2026} found a TFIM gain on a heavy-hex lattice where shared ancillas mediate both $ZZ$ couplings and parity checks; in all-to-all Iceberg compilation, single-site TFIM fields inflate the CNOT count directly.) Every budget in Table~\ref{tab:costs} was verified against 4,096 Monte Carlo runs, matching our exact finite-sample MSE within five standard errors (Fig.~\ref{fig:finitecheck}).

\subsection{Width scaling and calibration}



We next check how these savings scale with system width and respond to miscalibrated noise models. Under all-to-all connectivity, gate counts grow linearly with spin count $n$ and Trotter depth $s$, with asymptotic overheads $\Om\to1.08$ (XXZ), $0.73$ (fermion ring), and $2.25$ (TFIM) for checks every four steps (Table~\ref{tab:scaling} in Appendix~\ref{app:hardware}). At six spins (Table~\ref{tab:six_spin} in Appendix~\ref{app:hardware}), keeping gate infidelity fixed at $\delta=3\times10^{-4}$ increases total circuit noise and boosts hybrid CNOT savings over PEC to $16.5\times$ (XXZ) and $4.6\times$ (fermion ring); rescaling $\delta$ downward to match the four-spin infidelity sum $\delta C_b$ yields $4.9\times$ and $2.4\times$ savings, while TFIM stays near $0.40\times$ in both regimes.

To test calibration sensitivity, we hold the PEC inverse fixed at nominal infidelity $\delta=3\times10^{-4}$ while varying the true hardware infidelity from $-20\%$ to $+20\%$ (Fig.~\ref{fig:calibration} in Appendix~\ref{app:supplementary}). At $G=10^8$ and a $+10\%$ offset, the fermion-ring hybrid reaches RMSE 0.00441 (versus 0.0115 for unencoded PEC) and remains below 0.01 across the entire $\pm20\%$ range. The deeper XXZ circuit is tighter: a $+10\%$ offset nudges hybrid RMSE from 0.00816 to 0.0104 (though still well below miscalibrated PEC), illustrating that extra shots cannot remove bias from an inaccurate inverse.
\section{Hardware readout and routing}
\label{sec:stage3}

The hybrid savings in Section~\ref{sec:stage2} assume ideal mid-circuit syndrome measurements and all-to-all qubit connectivity. We now test how realistic readout errors and sparse chip layouts affect those gains.

\subsection{Noisy readout and early termination}
\label{sec:readoutmethods}

On real quantum hardware, mid-circuit syndrome readout is often noisier than two-qubit gates~\cite{hothem2025}. For the four-spin circuits of Table~\ref{tab:costs}, we model syndrome assignment error as an independent symmetric bit flip with probability $p\in[0,1\%]$ on every ancilla measurement, including the preparation flag (keeping terminal data readout ideal). Such flips can falsely reject a fault-free attempt or admit one with a nontrivial syndrome. This readout model excludes data-qubit decoherence during measurement and feedback latency, as well as syndrome-ancilla initialization and reset errors.

When execution stops immediately after the first failed flag or check instead of executing the remaining circuit to completion, the expected CNOT count per attempt drops from the full schedule to
\begin{equation}
\overline C=C_{\mathrm{pre}}+\sum_{j=1}^{R}\Delta C_j P_{\mathrm{sur},j-1},
\label{eq:abortcnot}
\end{equation}
where $C_{\mathrm{pre}}$ is the preparation cost (stage $0$), $\Delta C_j$ is the incremental CNOT count from the end of stage $j-1$ through check round $j$, and $P_{\mathrm{sur},j}$ is the probability of passing the preparation flag and the first $j$ check rounds (averaged over positive PEC sampling weights for hybrids; Appendix~\ref{app:hardware}). Stopping early leaves the distribution of accepted outcomes and their asymptotic bias unchanged; under budget $G$, we run $\lfloor G/\overline C\rfloor$ attempts so $G$ matches the expected executed CNOT count.

\begin{figure*}[t]
\centering
\includegraphics[width=0.92\textwidth]{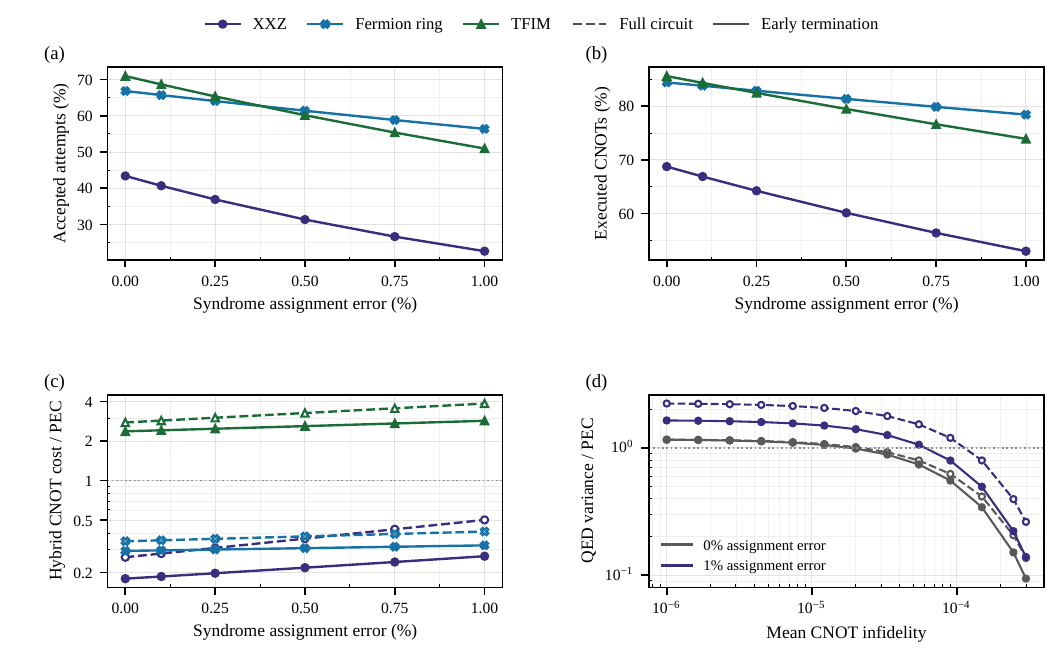}
\caption{Syndrome assignment errors and early termination for the Table~\ref{tab:costs} circuits. (a) Hybrid acceptance. (b) Average CNOTs executed as a fraction of the schedule. (c) Hybrid CNOT cost relative to PEC at RMSE 0.01. (d) QED-to-PEC variance ratio for XXZ at equal CNOT cost. Panels (a--c) use $\delta=3\times10^{-4}$.}
\label{fig:syndrome_readout}
\end{figure*}

Figure~\ref{fig:syndrome_readout} shows that readout flips hurt performance primarily by throwing away good shots rather than corrupting accepted ones. At $\delta=3\times10^{-4}$, increasing $p$ from 0 to 1\% cuts hybrid acceptance from 43.4\% to 22.6\% on XXZ and from 66.9\% to 56.4\% on the fermion ring [Fig.~\ref{fig:syndrome_readout}(a)], whereas fewer than 0.04\% of accepted shots harbor a missed syndrome (shifting polarization bias by under $5\times10^{-5}$). Early termination recovers most of the wasted gates: on XXZ at $p=1\%$, an average shot stops after 1,433 of its 2,707 scheduled CNOTs [Fig.~\ref{fig:syndrome_readout}(b)]. This cuts the RMSE at $10^8$ expected CNOTs from 0.0113 to 0.00824 and halves the budget needed for RMSE 0.01 from 127 million to 67.4 million expected CNOTs—still well below PEC's 253 million [Fig.~\ref{fig:syndrome_readout}(c)]. Similarly, the fermion-ring hybrid requires 7.03 million expected CNOTs (versus 21.8 million for PEC), while TFIM continues to favor unencoded runs. In the XXZ variance scan [Fig.~\ref{fig:syndrome_readout}(d)], $p=1\%$ pushes the full-circuit crossover from $\Lam\simeq0.067$ to $0.348$, which early termination pulls back down to $0.187$ ($0.056$ at $p=0$).

Two caveats bound this recovery. First, even at zero gate noise, passing all $R$ noisy check rounds decays exponentially as $(1-p)^{1+2R}$ while $\overline C$ saturates, so excessive check rounds eventually incur an exponential sampling penalty (Appendix~\ref{app:hardware}). Second, check rounds carry measurement and reset costs outside the CNOT count; dividing our net CNOT savings at $p=1\%$ by the total flag and check rounds shows that XXZ and fermion-ring hybrid savings survive up to 81 and 212 CNOT-equivalents per round under full-circuit execution (and conservatively 120 and 244 units with early termination). Replacing the final 12-CNOT round on $Z$-basis circuits with an 8-CNOT flagged $S_X$ check (extracting $S_Z$ from data readout) passes exhaustive single-fault checks (Appendix~\ref{app:hardware}) but lowers target cost by less than 0.4\%. We also checked imperfect resets in amplitude-damping PEC (Appendix~\ref{app:hardware}), where a 1\% reset error shifts four-spin XXZ RMSE at $10^8$ CNOTs only from 0.08168 to 0.08172.

\subsection{Routing and gadget faults}

\begin{figure}[t]
\centering
\includegraphics[width=\columnwidth]{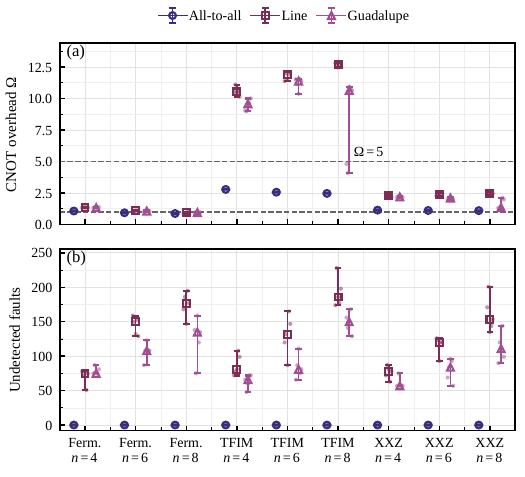}
\caption{Routing dependence across all-to-all, line, and Guadalupe coupling graphs (135 compilations). (a) Encoded-to-unencoded CNOT overhead. (b) Largest count of harmful undetected single faults in compiled preparation and check circuits. Small points show routing seeds; symbols and bars show medians and ranges.}
\label{fig:routing}
\end{figure}

Limited qubit connectivity changes both gate overhead and fault propagation~\cite{li2019sabre}. Figure~\ref{fig:routing} summarizes 135 Qiskit 2.2.3 compilations across XXZ, TFIM, and the fermion ring ($n=4,6,8$), three coupling graphs (all-to-all, line, and IBM Guadalupe), and five routing seeds. Under sparse connectivity, SWAP overhead pushes TFIM far beyond $\Om=5$, whereas XXZ and the fermion ring retain much lower overhead [Fig.~\ref{fig:routing}(a)].

More importantly, injecting single Pauli faults after every CNOT in the compiled preparation and check circuits exposes a sharp fault-tolerance gap [Fig.~\ref{fig:routing}(b)]. All-to-all compilations have zero single faults that corrupt the logical state while passing both the ancilla checks and an ideal codespace projection; by contrast, every sparse-graph compilation introduces dozens to over a hundred such undetected logical faults via routed SWAPs. Hardware compilation for error-detecting codes must therefore preserve gadget fault tolerance, not merely minimize SWAP count.

As a separate compilation check, replacing deterministic Trotter steps with randomized qDrift product formulas~\cite{campbell2019,childs2019random,chen2021} confirms that noise cancellation drives infinite-shot expectations back to the noiseless qDrift curve, but cannot remove the randomized formula's own sampling and approximation error (compared alongside zero-noise extrapolation~\cite{giurgica2020} in Fig.~\ref{fig:qdrift}, Appendix~\ref{app:supplementary}).
\section{A priori accuracy bounds}
\label{sec:stage4}


Every accuracy benchmark in Sections~\ref{sec:stage1}--\ref{sec:stage3} relied on classically computed target values, which are unavailable on large quantum simulations. For practical experiment design, we need a way to certify beforehand—using only the compiled circuit and calibrated error rates, without simulating the quantum state—that a hybrid schedule will reach RMSE $\epsilon$ using fewer CNOTs than unencoded PEC.

\subsection{Syndrome-schedule bound}
\label{sec:accuracy_bound}

Consider a calibrated depolarizing channel with independent syndrome error $p$. Under this model, composing physical noise with any of three local restricted inverses (the conditional inverse, the generator inverse, or the first-order local inverse of Papi\v{c} et~al.~\cite[Eq.~(4)]{papic2026}) yields a valid stochastic Pauli channel whose corrections preserve every fault's syndrome (Appendix~\ref{app:method_selection}). Because every encoded logical rotation commutes with $S_X$ and $S_Z$ and its compiled intermediate $R_Z$ gates commute with the transported stabilizers (Appendix~\ref{app:method_selection}), we never need to propagate the $2^N$-dimensional quantum state: tracking probabilities across just the four joint eigenvalue sectors of $(S_X,S_Z)$ through evolution gates and noisy check gadgets computes the exact acceptance probability $a$ in $O(C_d)$ classical time. The bound can therefore be evaluated beyond classically simulable widths, although it may become inconclusive when the residual-bias bound exceeds the target accuracy.

Let $a_{\mathrm{id}}$ be a lower bound on the probability that a shot both passes all checks and leaves the ideal logical state undisturbed—computed by multiplying the probability of no effective error on any evolution CNOT by the probability of either zero faults or a single benign fault (acting trivially on the codespace) with error-free readout at every preparation and check stage. Because all other accepted trajectories have total probability at most $a-a_{\mathrm{id}}$, the infinite-shot hybrid mean $\mu_\infty$ obeys
\begin{equation}
|\mu_\infty-\mu_{\mathrm T}|\le B,\qquad
B=2\left(1-\frac{a_{\mathrm{id}}}{a}\right),
\label{eq:accepted_bias_bound}
\end{equation}
for any observable with outcomes in $[-1,1]$.

For a finite attempt count $M$, letting $J_M$ bound $\mathbb E[(\widehat\mu_h-\mu_\infty)^2]$ and $K_M$ bound $|\mathbb E\widehat\mu_h-\mu_\infty|$ (derived in Appendix~\ref{app:method_selection} from $a$, $\Gamma$, and $M$ alone, including $D\le0$ events), expanding the squared error relative to $\mu_{\mathrm T}$ yields
\begin{equation}
\operatorname{MSE}_{\mathrm T}(\widehat\mu_h)
\le B^2+J_M+2BK_M.
\label{eq:cert_mse}
\end{equation}
Setting $\Gamma=1$ gives the same bound for standalone QED. For the gatewise unencoded PEC estimator defined in Eq.~\eqref{eq:pecmean}, Eq.~\eqref{eq:pecvarsingle} gives $\operatorname{MSE}_{\mathrm T}\le\Gamma^2/M$ (since $|Y|\le1$ implies $\mathbb E(Y^2)\le1$ and $\mu_{\mathrm T}^2\ge0$), and for any Pauli observable with outcomes $\pm1$ ($Y^2=1$ and $\mu_{\mathrm T}^2\le1$), $\operatorname{MSE}_{\mathrm T}\ge(\Gamma^2-1)/M$. Consequently, whenever the sufficient hybrid CNOT budget lies below the gatewise PEC lower bound $C_b(\Gamma^2-1)/\epsilon^2$, the hybrid is guaranteed to reach RMSE $\epsilon$ with fewer CNOTs than this gatewise PEC implementation for every Pauli observable in the measurement basis (observable-specific optimized PEC constructions may have a different sampling norm).

\subsection{Certified budgets and verification}
\label{sec:selection_results}

\begin{figure*}[t]
\centering
\includegraphics[width=\textwidth]{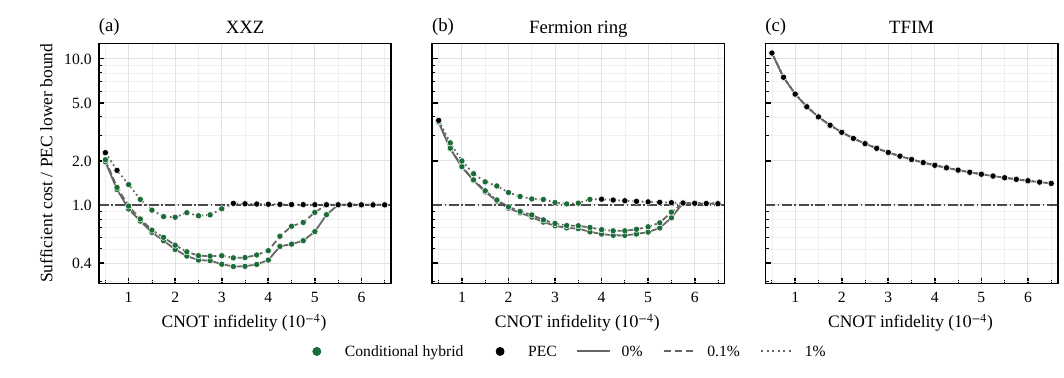}
\caption{State-independent sufficient CNOT budget for RMSE 0.01 relative to the gatewise unencoded PEC lower bound for Pauli outcomes. Markers identify the chosen method at each infidelity, line styles indicate syndrome errors, and points below unity guarantee a hybrid CNOT reduction over gatewise PEC for any $Z$-basis Pauli observable relative to the noiseless Trotter circuit.}
\label{fig:method_selection}
\end{figure*}

We apply this state-independent certificate to the circuits of Table~\ref{tab:costs} under depolarizing noise, optimizing over protocol and check interval (every 1, 2, 4, or 8 Trotter steps) from the compiled gate schedule, CNOT infidelity $\delta$, and readout error $p$ alone. Figure~\ref{fig:method_selection} plots the lowest certified CNOT budget divided by the unencoded PEC lower bound, and Table~\ref{tab:certified} compares key operating points against exact density-matrix simulations.

\begin{table}[t]
\caption{Certified CNOT budgets (in millions) for RMSE 0.01 at $\delta=3\times10^{-4}$ and $p=0.1\%$, with independent density-matrix verification on the four local $Z$ observables (exact evolution).}
\label{tab:certified}
\centering
\footnotesize
\setlength{\tabcolsep}{3.5pt}
\begin{tabular}{@{}lrrrrr@{}}
\toprule
Circuit & Method & Suff.\ & PEC lower & Hybrid & PEC\\
 & (steps) & budget & bound & RMSE & RMSE\\
\midrule
XXZ ($n=4$) & Cond.\ (2) & 325 & 724 & 0.00744 & 0.0151\\
Ring ($n=4$) & Cond.\ (2) & 48.7 & 65.2 & 0.00791 & 0.0125\\
TFIM ($n=4$) & PEC & 6.83 & 2.99 & --- & ---\\
XXZ ($n=6$) & Cond.\ (1) & 6,106 & 12,542 & --- & ---\\
Ring ($n=6$) & Cond.\ (1) & 156 & 438 & --- & ---\\
TFIM ($n=6$) & PEC & 16.7 & 10.3 & --- & ---\\
\bottomrule
\end{tabular}
\par\smallskip
\raggedright\footnotesize
Sufficient budgets and gatewise PEC lower bounds apply to any $Z$-basis Pauli observable relative to the noiseless Trotter circuit. Unlike Table~\ref{tab:costs}, which considers averaged polarizations, these PEC lower bounds assume outcomes $Y=\pm1$. When PEC is selected, the sufficient-to-lower-bound ratio is $\Gamma^2/(\Gamma^2-1)$, up to integer-shot rounding. The last two columns report the maximum exact-evolution RMSE over the four single-site $Z$ observables at the certified four-spin hybrid budgets.
\end{table}

Three clear conclusions emerge from Fig.~\ref{fig:method_selection} and Table~\ref{tab:certified}:

First, the bound certifies substantial CNOT savings before computing any expectation value. At $\delta=3\times10^{-4}$ and $p=0.1\%$, it selects the conditional hybrid with checks every two steps for both XXZ and the fermion ring, guaranteeing a more than twofold CNOT reduction over gatewise unencoded PEC for any $Z$-basis Pauli observable of four-spin XXZ (325 million versus 724 million) and a reduction for the fermion ring (48.7 million versus 65.2 million). For TFIM, unencoded PEC yields the smallest sufficient budget among the evaluated methods. Extending the same four-sector calculation to six spins certifies hybrid budgets lower than the gatewise PEC lower bound by factors of 2.05 (XXZ) and 2.80 (fermion ring).

Second, independent density-matrix simulations confirm that the certified budgets are reliable. Across 18 physical settings (126 selected estimates), all 126 stay below RMSE 0.01 relative to the noiseless Trotter circuit, and 118 stay below 0.01 even against exact continuous-time evolution (maximum RMSE 0.010003). At the $\delta=3\times10^{-4}, p=0.1\%$ setting of Table~\ref{tab:certified}, all four local $Z$ observables meet the exact-evolution target under the hybrid (maximum RMSE 0.00744 for XXZ and 0.00791 for the fermion ring), whereas unencoded PEC at those same budgets exceeds the target (0.0151 and 0.0125). Using the generator or first-order local inverse on the same check schedules agrees with the conditional hybrid within $2\times10^{-6}$.

Third, the bound clarifies both check-interval design and readout sensitivity. As shown in Appendix~\ref{app:method_selection}, under ideal checks the two-fault residual bias scales as $O(k_{\mathrm{chk}}/s)$ at fixed bare exposure (where $k_{\mathrm{chk}}$ is the check interval in Trotter steps and $s$ is the total Trotter depth), so checking more often suppresses bias while adding gadget CNOTs and readout-error losses; balancing these effects selects the two-step interval in Fig.~\ref{fig:method_selection}. Raising syndrome error from 0.1\% to 1\% shrinks the certifiable hybrid window from 17 to 7 of the 25 tested infidelities for XXZ, and from 15 to zero for the fermion ring. (By comparison, in the 1,344 paired observable checks of Fig.~\ref{fig:cadence}, standalone QED has lower variance than PEC in 781 cases, yet 644 fail the 0.01 bias limit.)
\section{Discussion}
\label{sec:discussion}

Judging error-suppression protocols by total physical CNOTs at a fixed target accuracy—rather than by sampling variance alone—yields three practical rules for digital Hamiltonian simulation. First, error detection is most advantageous when the Hamiltonian compiles with minimal gate overhead ($\Om\approx 1$, as in XXZ and the fermion ring, rather than local-field Ising chains like TFIM). Second, standalone QED hits an undetected-fault bias ceiling at over half of its variance crossovers, so reaching high accuracy requires a hybrid protocol that cancels only undetected evolution faults—evaluated with exact finite-sample MSE rather than large-sample ratio approximations that fail when signed denominators cross zero. Third, mid-circuit readout flips and sparse hardware routing must be kept in check: early termination recovers most readout-induced rejection losses, whereas naive SWAP routing inside check gadgets introduces harmful single-fault logical errors.

Two parts of our analysis carry beyond the small-system simulations used to test them. Both the weak-noise overhead ceiling $\Om_{\max}=4/f_{\mathrm{det}}$ and the $O(C_d)$ four-sector accuracy certificate operate directly on the compiled gate schedule and calibrated error rates, selecting check intervals and guaranteeing $>2\times$ CNOT savings over unencoded PEC without $2^N$-dimensional state simulation. More broadly, the tension among encoding overhead, check interval, and silent bias applies to any distance-two or low-distance detection code where single-gate faults can pass postselection, while higher-distance codes reduce bias only at steeper circuit overhead.

Several open problems remain. Our restricted hybrids cancel single undetected faults; extending them to higher-order spacetime inverses~\cite{fischer2026} could suppress syndrome-canceling fault pairs at larger widths, provided the extra sampling overhead remains modest. Likewise, deploying our a priori bounds on hardware will require incorporating calibration uncertainty and characterization cost~\cite{strikis2021}, data-qubit decoherence during mid-circuit readout and feedback latency, measurement crosstalk, and terminal readout errors. Grounding protocol selection in fixed-accuracy gate accounting offers a direct way to determine where detection, mitigation, or their combination genuinely extends the reach of noisy quantum simulators. Optimized bond synthesis may substantially reduce the bare PEC cost, but extending the comparison to such compilation is left for future work.

\section*{Acknowledgements}
The authors thank Crispin Barnes for his guidance and valuable suggestions. The authors also acknowledge the use of AI-based tools for language polishing and code debugging assistance. All scientific content and results were verified by the authors.

\section*{Code and data availability}
The source code and configuration files used in this work are publicly available at https://github.com/easonoob/hamiltonian-simulation/. All numerical data were obtained through classical simulations and can be reproduced using the code and instructions provided in the repository.

\appendix
\section{Observables and simulation setup}
\label{app:models}

\subsection{Measured observables}

In the exact-evolution benchmarks (Section~\ref{sec:stage2}), we evaluate four observables: the staggered $Z$ polarization $M_Z^{\mathrm s}=\frac1n\sum_{j=0}^{n-1}(-1)^jZ_j$ (XXZ and fermion ring) or mean $Z$ polarization $M_Z=\frac1n\sum_{j=0}^{n-1}Z_j$ (TFIM), the nearest-neighbor correlators
\begin{equation}
C_{ZZ}=\frac1{n-1}\sum_{j=0}^{n-2}Z_jZ_{j+1},\qquad
C_{XX}=\frac1{n-1}\sum_{j=0}^{n-2}X_jX_{j+1},
\end{equation}
and the return probability $P_0(t)=|\langle\psi_0|e^{-iHt}|\psi_0\rangle|^2$.

The broader trajectory benchmarks (Section~\ref{sec:stage1}) also measure single-site operators, bond averages, parity operators, and Pauli strings, keeping all non-static observables whose noiseless expectation varies by at least $10^{-6}$ over the sampled times. Observables measured in the same basis share bitstring outcomes, so their second moments include correlations among terms (for example, the variance of $M_Z$ is computed from its full outcome distribution instead of $1-\mu^2$).

\subsection{Preparation and check circuits}

Encoded computational inputs are prepared with a GHZ-type CNOT ladder and a flag measurement ($N+1$ CNOTs), followed by logical $X$ gates setting the input bitstring. Each full syndrome round measures $S_X$ and $S_Z$ using two ancillas ($2N$ CNOTs), giving scheduled count $C_d=C_{\mathrm{rot}}+(N+1)+2NR$ across $R$ rounds, with data readout providing the basis-aligned stabilizer check. For each data qubit $q=0,\ldots,N-1$ in order, we apply $\mathrm{CNOT}_{q\to a_Z}$ followed by $\mathrm{CNOT}_{a_X\to q}$ for $q\in\{0,N-2\}$, and reverse this order otherwise. For alternative-code comparisons, standard bit-repetition, phase-repetition, and five-qubit codes~\cite{laflamme1996} are charged for their preparation, check, and decoding CNOTs.

\subsection{Simulation grids}

All noisy circuits are simulated by density-matrix propagation to obtain exact joint probabilities over acceptance, correction sign, and measurement outcome. Empirical finite-budget checks draw Monte Carlo trials from the corresponding multinomial distributions: 512 trials per condition in Fig.~\ref{fig:bias}(f), 1,024 trials across 62 strengths ($\delta\in[7.5\times10^{-5},9\times10^{-3}]$) and five budgets ($10^5\text{--}10^7$) in the 90-case finite-budget benchmark, 256 trials across 71,280 exact-evolution records (five Hamiltonian--width families, two check intervals, three Pauli channels, 11 exposures $\delta C_b\in[0.03,1.2]$, three calibration offsets $-10\%,0,+10\%$, budgets $10^6\text{--}10^8$), and 4,096 trials to verify each finite target budget in Table~\ref{tab:costs}.

For the crossover analysis (Fig.~\ref{fig:crossover}), we take the geometric mean of $r$ across retained observables within each circuit and locate $r=1$ by linearly interpolating $\log r$ against $\log\lambda$ (applying the same interpolation to analytical predictions; out-of-grid crossings are reported as bounds). For finite-budget curves, we take the median RMSE across observables within each circuit and then the median across circuits so every circuit carries equal weight; denominator-failure frequencies are likewise averaged equally across circuits. Uncertainty intervals use 4,000 family-level bootstrap resamples~\cite{efron1979}, grouping circuits by Hamiltonian, width, and evolution schedule.
\section{Variance, acceptance, and crossovers}
\label{app:statistics}

\subsection{Finite-sample QED variance}

Let $\mu_d$ be the mean observable outcome conditioned on acceptance, $\sigma_d^2$ the conditional variance, $K\sim\mathrm{Binomial}(M,a)$ the number of accepted attempts among $M$ independent runs, and $p_0=\Pr(K=0)=(1-a)^M$. Conditioned on $K=j\ge1$, the accepted sample mean $\widehat\mu_d$ satisfies $\mathbb E[\widehat\mu_d\mid K=j]=\mu_d$ and $\operatorname{Var}(\widehat\mu_d\mid K=j)=\sigma_d^2/j$; for $K=0$ we assign $\widehat\mu_d=0$, so $\mathbb E[\widehat\mu_d\mid K=0]=0$ and $\operatorname{Var}(\widehat\mu_d\mid K=0)=0$. By the law of total expectation,
\begin{equation}
\mathbb E\widehat\mu_d=\sum_{j=1}^M \mu_d\Pr(K=j)=\mu_d(1-p_0).
\end{equation}
By the law of total variance, $\operatorname{Var}(\widehat\mu_d)=\mathbb E[\operatorname{Var}(\widehat\mu_d\mid K)]+\operatorname{Var}(\mathbb E[\widehat\mu_d\mid K])$. Since $\mathbb E[\widehat\mu_d\mid K]=\mu_d\mathbf 1_{K>0}$ is a Bernoulli variable scaled by $\mu_d$ with success probability $1-p_0$, its variance is $\mu_d^2 p_0(1-p_0)$, yielding
\begin{equation}
\operatorname{Var}(\widehat\mu_d)
=\sigma_d^2\sum_{j=1}^M\frac{\Pr(K=j)}{j}
+\mu_d^2p_0(1-p_0).
\label{eq:detfinitevariance}
\end{equation}
Relative to any reference $\mu$, substituting $\mathbb E\widehat\mu_d-\mu=(\mu_d-\mu)(1-p_0)-\mu p_0$ into Eq.~\eqref{eq:mse} and using $(\mu_d-\mu)^2(1-p_0)^2-2\mu(\mu_d-\mu)p_0(1-p_0)+\mu^2p_0^2+\mu_d^2p_0(1-p_0)=(\mu_d-\mu)^2(1-p_0)+\mu^2p_0$ gives the exact finite-$M$ MSE:
\begin{equation}
\operatorname{MSE}(\widehat\mu_d;\mu)
=(\mu_d-\mu)^2(1-p_0)+\mu^2p_0
+\sigma_d^2\sum_{j=1}^M\frac{\Pr(K=j)}{j}.
\label{eq:detfinitemse}
\end{equation}

To establish the large-$M$ asymptotics for fixed $a>0$, let $\mathcal G_K=\{|K-Ma|\le Ma/2\}$. By Hoeffding's inequality for the sum of $M$ Bernoulli$(a)$ indicators, $\Pr(K\notin\mathcal G_K)\le 2e^{-Ma^2/2}$. For every $K\ge1$, direct algebra verifies the exact identity
\begin{equation}
\frac1K=\frac1{Ma}-\frac{K-Ma}{(Ma)^2}+\frac{(K-Ma)^2}{(Ma)^2 K}.
\end{equation}
Taking expectations on $\mathcal G_K$ (where $K\ge Ma/2$), the quadratic remainder is bounded by
\begin{align}
0\le\mathbb E\!\left[\frac{(K-Ma)^2}{(Ma)^2 K}\mathbf 1_{\mathcal G_K}\right]
&\le\frac{2\,\mathbb E[(K-Ma)^2]}{(Ma)^3}\nonumber\\
&=\frac{2(1-a)}{M^2a^2}=O(M^{-2}),
\end{align}
while the linear term satisfies $|\mathbb E[(K-Ma)\mathbf 1_{\mathcal G_K}]|=|\mathbb E[(K-Ma)\mathbf 1_{\mathcal G_K^c}]|\le M\Pr(K\notin\mathcal G_K)\le 2Me^{-Ma^2/2}$, which decays exponentially in $M$. Outside $\mathcal G_K$, $1/K\le1$ for $K\ge1$, so that contribution is at most $2e^{-Ma^2/2}$. Combining both regions gives
\begin{equation}
\sum_{j=1}^M\frac{\Pr(K=j)}{j}=\frac1{Ma}+O(M^{-2}).
\end{equation}
Because $p_0=(1-a)^M$ also vanishes exponentially in $M$, multiplying Eq.~\eqref{eq:detfinitevariance} by $G$ with $M=\lfloor G/C_d\rfloor$ yields $V_d=\lim_{G\to\infty}G\operatorname{Var}(\widehat\mu_d)=C_d\sigma_d^2/a$.

\subsection{Ideal acceptance and PEC norm}

Let $\mathcal S$ be the commuting stabilizer group measured in a check round ($|\mathcal S|=4$ for a full Iceberg check with generators $S_X,S_Z$, or $|\mathcal S|=2$ for a single stabilizer). Expanding the product of individual $+1$ eigenspace projectors gives
\begin{equation}
\Pi_{\mathcal S}=\prod_{\alpha}\frac{I+S_\alpha}{2}
=\frac1{|\mathcal S|}\sum_{Q\in\mathcal S}Q.
\end{equation}
To evaluate $\operatorname{Tr}(\Pi_{\mathcal S}\rho)$ after a noisy interval, note first that averaging over all 16 two-qubit Paulis yields the complete Pauli twirl $\mathcal T(\rho)=\frac1{16}\sum_P P\rho P=I_4\operatorname{Tr}(\rho)/4$: for any two-qubit Pauli $R\ne I_4$, exactly half of the 16 Paulis commute with $R$ and half anticommute, so $\mathcal T(R)=0$, whereas $\mathcal T(I_4)=I_4$; expanding $\rho$ in the Pauli basis establishes the identity and shows $\mathcal D_\lambda=(1-\lambda)\mathcal I+\lambda\mathcal T=(1-15\lambda/16)\mathcal I+(\lambda/16)\sum_{P\ne I_4}\mathcal P_P$. Since $\mathcal D_\lambda$ is self-adjoint in the Hilbert--Schmidt inner product, its adjoint multiplies $I_4$ by $1$ and every nonidentity two-qubit Pauli by $1-\lambda$.

Suppose the input state lies in the codespace ($\operatorname{Tr}(Q\rho_0)=1$ for all $Q\in\mathcal S$) and ideal backward propagation through the interval maps each checked stabilizer $Q\in\mathcal S$ back to itself. For each nonidentity stabilizer $Q\in\mathcal S\setminus\{I\}$, let $g_Q$ count the depolarizing CNOT locations at which the backward-propagated Pauli operator acts nontrivially on the affected qubit pair. Propagating $Q$ backward across the interval multiplies it by $1-\lambda$ at each of those $g_Q$ locations, so $\operatorname{Tr}(Q\rho)=(1-\lambda)^{g_Q}$. Taking the expectation of $\Pi_{\mathcal S}$ yields
\begin{equation}
P_{\mathcal S}=\frac{1+\sum_{Q\in\mathcal S\setminus\{I\}}(1-\lambda)^{g_Q}}{|\mathcal S|}.
\label{eq:acceptgeneral}
\end{equation}
When every transported nonidentity stabilizer acts nontrivially on all $g$ locations ($g_Q=g$), Eq.~\eqref{eq:acceptgeneral} reduces to $P_{\mathcal S}(g)=[1+(|\mathcal S|-1)(1-\lambda)^g]/|\mathcal S|$, which for $|\mathcal S|=4$ gives Eq.~\eqref{eq:fullaccept}.

We can also check the first-order rejection rate directly by fault counting. At any depolarized qubit pair where the two transported stabilizers restrict to linearly independent two-qubit Paulis $A,B$ modulo phases, each generator imposes one linear parity constraint over $\mathbb F_2^4$ on the symplectic representation of a two-qubit Pauli fault. Since $A$ and $B$ are independent, the two constraints cut the 16 two-qubit Paulis to a Pauli subgroup $\mathcal U$ modulo phases of size $16/2^2=4$ (identity plus three undetected faults, e.g., $\{II,XX,YY,ZZ\}$ at a check boundary or $\{II,XI,IZ,XZ\}$ after conjugation by a CNOT). The remaining 12 nonidentity Paulis anticommute with at least one stabilizer and are rejected, giving a first-order rejection probability of $12\times(\lambda/16)=3\lambda/4$ (and $8\times(\lambda/16)=\lambda/2$ for a single stabilizer).

Because an accepted ideal full check projects the state back into the codespace and Eq.~\eqref{eq:acceptgeneral} is independent of the logical state, passing probabilities multiply across checking intervals. Writing $g_j$ for the data-CNOT count of interval $j$ and $\kappa_j=1-1/|\mathcal S_j|$, expanding $P_{\mathcal S_j}(g_j)=1-\kappa_j\lambda g_j+O(\lambda^2 g_j^2)$ and taking logarithms via $\log(1-x)=-x+O(x^2)$ yields
\begin{equation}
\log a=-\lambda\sum_j\kappa_j g_j+O\!\left(\lambda^2\sum_j g_j^2\right).
\end{equation}
Setting $\kappa_j=3/4$ gives Eq.~\eqref{eq:logaccept}, and replacing $\sum_j g_j$ by the full encoded count $C_d$ gives $a\simeq e^{-3\lambda C_d/4}$. For a general weak Pauli channel $\mathcal E=(1-p_{\mathrm{err}})\mathcal I+\sum_{P\ne I_4}p_P\mathcal P_P$ ($p_{\mathrm{err}}=\sum_{P\ne I_4}p_P\ll1$), expanding $\mathcal E^{-1}=\mathcal I+(\mathcal I-\mathcal E)+O(p_{\mathrm{err}}^2)=(1+p_{\mathrm{err}})\mathcal I-\sum_{P\ne I_4}p_P\mathcal P_P+O(p_{\mathrm{err}}^2)$ gives $\gamma=1+2p_{\mathrm{err}}+O(p_{\mathrm{err}}^2)$ and $\log\Gamma^2=4p_{\mathrm{err}}C_b+O(p_{\mathrm{err}}^2 C_b)$. If an ideal check rejects a probability-weighted fraction $f_{\mathrm{det}}$ of nonidentity faults, then $\log a\simeq -f_{\mathrm{det}}p_{\mathrm{err}}C_d$, yielding $r\simeq\Om e^{-(4-f_{\mathrm{det}}\Om)p_{\mathrm{err}}C_b}$ and $\Om_{\max}=4/f_{\mathrm{det}}$ (with $p_{\mathrm{err}}=15\lambda/16$ and $f_{\mathrm{det}}=4/5$ recovering Eq.~\eqref{eq:crossover}).

For the depolarizing PEC inverse, note that $\mathcal T^2=\mathcal T$. Writing $\mathcal D_\lambda^{-1}=\alpha_0\mathcal I+\beta_0\mathcal T$ and composing with $\mathcal D_\lambda=(1-\lambda)\mathcal I+\lambda\mathcal T$ gives
\begin{equation}
\mathcal D_\lambda(\alpha_0\mathcal I+\beta_0\mathcal T)
=(1-\lambda)\alpha_0\mathcal I+(\beta_0+\lambda\alpha_0)\mathcal T=\mathcal I.
\end{equation}
Solving $(1-\lambda)\alpha_0=1$ and $\beta_0+\lambda\alpha_0=0$ for $\lambda<1$ yields
\begin{equation}
\mathcal D_\lambda^{-1}=\frac{\mathcal I-\lambda\mathcal T}{1-\lambda}
=\frac{16-\lambda}{16(1-\lambda)}\mathcal I
-\frac{\lambda}{16(1-\lambda)}\sum_{P\ne I_4}\mathcal P_P.
\end{equation}
Thus $c_{I_4}=(16-\lambda)/[16(1-\lambda)]>0$ and $c_{P\ne I_4}=-\lambda/[16(1-\lambda)]<0$. Summing $|c_P|$ gives the single-gate norm
\begin{equation}
\gamma=|c_{I_4}|+15|c_{P\ne I_4}|=\frac{16+14\lambda}{16(1-\lambda)}
=\frac{1+7\lambda/8}{1-\lambda},
\end{equation}
and expanding $\log\gamma=\log(1+7\lambda/8)-\log(1-\lambda)=\frac{15}{8}\lambda+O(\lambda^2)$ across $C_b$ independent CNOTs ($\Gamma=\gamma^{C_b}$) gives $\log\Gamma^2=2C_b\log\gamma=\frac{15}{4}\lambda C_b+O(C_b\lambda^2)$, which is Eq.~\eqref{eq:gamma}. Sampling each Pauli $P$ with probability $|c_P|/\gamma$ and multiplying the outcome by $\gamma\operatorname{sgn}(c_P)$ implements $\sum_P(|c_P|/\gamma)\,\gamma\operatorname{sgn}(c_P)\mathcal P_P=\sum_P c_P\mathcal P_P=\mathcal D_\lambda^{-1}$ in expectation. Composing across all $C_b$ locations yields $\mathbb E\widehat\mu_p=\mu_{\mathrm T}$, and independence across attempts with $(\Gamma s_i Y_i)^2=\Gamma^2 Y_i^2$ yields Eq.~\eqref{eq:pecvarsingle}.

\subsection{Bias, reference shift, and crossover checks}

For a general estimator with finite-budget bias $\mathbb E\widehat\mu-\mu=b+b_1/G+O(G^{-2})$ and variance $\operatorname{Var}(\widehat\mu)=V/G+O(G^{-2})$, substituting into Eq.~\eqref{eq:mse} gives
\begin{equation}
\operatorname{MSE}=b^2+\frac{V+2bb_1}{G}+O(G^{-2}),
\end{equation}
confirming why the asymptotic variance coefficient $V$ alone suffices for QED (where $b_1$ vanishes exponentially) and unencoded PEC (where $b_1=0$), but not for a hybrid ratio estimator with $b_1\ne0$.

Because an ideal full Iceberg check rejects $4/5$ of single nonidentity faults at each location, counting surviving fault locations suggests $b_d\simeq\Om b_0/5$ whenever encoded and bare faults perturb the observable comparably (Fig.~\ref{fig:bias}). To bound the change in RMSE when shifting reference from $\mu_{\mathrm T}$ to $\mu_{\mathrm{ex}}$, write $\Delta=\mu_{\mathrm T}-\mu_{\mathrm{ex}}$ and note that $\operatorname{RMSE}(\widehat\mu;\mu)=\|\widehat\mu-\mu\|_2\equiv(\mathbb E|\widehat\mu-\mu|^2)^{1/2}$. Applying the $L^2$ triangle inequality to $(\widehat\mu-\mu_{\mathrm{ex}})=(\widehat\mu-\mu_{\mathrm T})+\Delta$ in both directions gives
\begin{equation}
\left|\operatorname{RMSE}(\widehat\mu;\mu_{\mathrm{ex}})
-\operatorname{RMSE}(\widehat\mu;\mu_{\mathrm T})\right|
\le|\mu_{\mathrm T}-\mu_{\mathrm{ex}}|.
\end{equation}

Table~\ref{tab:prediction} compares observed ($\Lam_{\mathrm{obs}}$) and predicted ($\Lam_{\mathrm{th}}$) crossover exposures on the 35 resolved crossings (of 42 circuits) using $e_{\mathrm{rel}}=|\Lam_{\mathrm{obs}}-\Lam_{\mathrm{th}}|/\Lam_{\mathrm{th}}$ and fold error $f=\max(\Lam_{\mathrm{obs}}/\Lam_{\mathrm{th}},\Lam_{\mathrm{th}}/\Lam_{\mathrm{obs}})$. The finite-noise prediction plugs Eqs.~\eqref{eq:fullaccept} and~\eqref{eq:gamma} directly into Eq.~\eqref{eq:ratio} at $\nu=1$ (using $g=C_{\mathrm{fc}}/R_{\mathrm{fc}}$ across $R_{\mathrm{fc}}$ full checks and $[1+(1-\lambda)^{C_{\mathrm{end}}}]/2$ for any trailing single-parity interval); both parameter-free predictions classify 40 of 42 grid statuses correctly. The baselines omit rejection ($a=1,\nu=1$) or fit one median scale from the other six Hamiltonians (excluding all widths of the tested Hamiltonian $h$): constant $E_{-h}=\exp[\operatorname{median}_{i:h_i\ne h}\log\Lam_i]$ and $A_{-h}\log\Om$ with $A_{-h}=\exp[\operatorname{median}_{i:h_i\ne h}\log(\Lam_i/\log\Om_i)]$. Bootstrapping the seven Hamiltonian groups (10,000 resamples) gives a 95\% interval of 5.7--17.4\% for the analytical median error (11.8\% normalized by $\Lam_{\mathrm{obs}}$; max fold error 1.87).

\begin{table}[t]
\caption{Descriptive prediction errors for the 35 resolved crossings. The two fitted baselines exclude the test Hamiltonian and all its widths.}
\label{tab:prediction}
\centering
\small
\begin{tabular}{@{}lrr@{}}
\toprule
Prediction & Median $e_{\mathrm{rel}}$ & Median $f$\\
\midrule
Analytical approximation & 13.2\% & 1.13\\
Finite-noise approximation & 10.0\% & 1.11\\
Rejection omitted & 41.7\% & 1.44\\
Fitted $\log\Om$ baseline & 54.1\% & 1.74\\
Fitted constant exposure & 95.2\% & 4.95\\
\bottomrule
\end{tabular}
\end{table}
\section{Hybrid estimators and accuracy bounds}
\label{app:hybrid}

\subsection{Local undetected-fault inverses}

At evolution CNOT $\ell$ with local Pauli error channel $\mathcal E_\ell=\sum_P p_{\ell P}\mathcal P_P$, let $\mathcal U_\ell$ be the subgroup of local two-qubit Paulis (including $I_4$) that commute with the backward-propagated stabilizers and thus produce a trivial syndrome over the ideal remainder of the checking interval. The full inverse uses $\mathcal E_\ell^{-1}$. The conditional inverse instead computes the total undetected probability $p_{\mathcal U_\ell}=\sum_{P\in\mathcal U_\ell}p_{\ell P}$ and inverts the normalized conditional channel on $\mathcal U_\ell$:
\begin{equation}
\mathcal E_{\ell\mid\mathcal U}
=\frac1{p_{\mathcal U_\ell}}\sum_{P\in\mathcal U_\ell}p_{\ell P}\mathcal P_P,
\qquad
\mathcal Q_{\ell,c}=\mathcal E_{\ell\mid\mathcal U}^{-1}.
\label{eq:conditionalinverse}
\end{equation}
Because Pauli superoperators commute and diagonalize in the Pauli basis (via Walsh--Hadamard characters), $\mathcal Q_{\ell,c}$ is supported on $\mathcal U_\ell$ and expands into signed Pauli weights summing to one.

For the generator inverse, suppose $\mathcal E_\ell$ admits a Pauli-Lindblad generator representation~\cite{lindblad1976,vandenberg2023},
\begin{equation}
\mathcal E_\ell=\exp\!\left[\sum_{P\ne I_4}r_{\ell P}(\mathcal P_P-\mathcal I)\right],
\qquad r_{\ell P}\ge0.
\end{equation}
Following the first-order truncation of the postselected noise expansion of Ref.~\cite{fischer2026}, we invert only the generators corresponding to individually undetected faults:
\begin{equation}
\mathcal Q_{\ell,g}
=\exp\!\left[-\sum_{\substack{P\in\mathcal U_\ell\\P\ne I_4}}
r_{\ell P}(\mathcal P_P-\mathcal I)\right].
\label{eq:generatorinverse}
\end{equation}
Both $\mathcal Q_{\ell,c}$ and $\mathcal Q_{\ell,g}$ are expanded into exact local Pauli coefficients and sampled like unencoded PEC. Multi-gate fault pairs with canceling syndromes and noise in preparation or check gadgets remain uncorrected.

\subsection{Finite-sample MSE}

For one attempt, let $q_\pm(y)=\Pr(S=\pm1,Y=y)$ and $q_0=\Pr(S=0)$ be the joint probabilities averaged over physical noise and PEC sign sampling, with $q_0+\sum_y[q_+(y)+q_-(y)]=1$. Over $M$ independent attempts, $D=\sum_{i=1}^M S_i\in\{-M,\ldots,M\}$. Introducing a formal variable $z$ and the Laurent generating polynomial
\begin{equation}
F(z)=\mathbb E[z^S]
=q_0+\sum_y\bigl[q_+(y)z+q_-(y)z^{-1}\bigr],
\label{eq:F}
\end{equation}
independence across attempts gives $\mathbb E[z^D]=\prod_{i=1}^M \mathbb E[z^{S_i}]=F(z)^M$. Extracting the coefficient of $z^d$, denoted $[z^d]$, therefore yields $[z^d]F(z)^M=\Pr(D=d)$.

Fix a reference $\mu$ and define the centered single-attempt variable $W_i=S_i(Y_i-\mu)$, so that $U-\mu D=\sum_{i=1}^M W_i$. Define the auxiliary Laurent polynomials
\begin{align}
A_1(z)&=\mathbb E[W_i z^{S_i}]
=\sum_y(y-\mu)\bigl[q_+(y)z-q_-(y)z^{-1}\bigr],\\
A_2(z)&=\mathbb E[W_i^2 z^{S_i}]
=\sum_y(y-\mu)^2\bigl[q_+(y)z+q_-(y)z^{-1}\bigr],
\end{align}
where $S_i=-1$ flips the sign in $A_1(z)$ while $S_i^2=1$ enters positively in $A_2(z)$. Expanding $(\sum_{i=1}^M W_i)^2=\sum_{i=1}^M W_i^2+\sum_{i\ne j}W_i W_j$ separates into $M$ identical diagonal terms with $\mathbb E[W_i^2 z^D]=\mathbb E[W_i^2 z^{S_i}]\prod_{r'\ne i}\mathbb E[z^{S_{r'}}]=A_2(z)F(z)^{M-1}$ and $M(M-1)$ identical off-diagonal pairs with $\mathbb E[W_i W_j z^D]=A_1(z)^2 F(z)^{M-2}$. Summing these gives the generating polynomial for the centered second moment:
\begin{align}
\mathcal H_M(z)&\equiv\mathbb E[(U-\mu D)^2z^D]\nonumber\\
&=MA_2(z)F(z)^{M-1}+M(M-1)A_1(z)^2F(z)^{M-2}
\label{eq:H}
\end{align}
(omitting the second term for $M=1$). By definition, $[z^d]\mathcal H_M(z)=\mathbb E[(U-\mu D)^2\mathbf 1_{D=d}]$. Because $(\widehat\mu_h-\mu)^2$ equals $(U-\mu D)^2/d^2$ when $D=d\ne0$ and $\mu^2$ when $D=0$, summing over all disjoint outcomes $d\in\{-M,\ldots,M\}$ establishes the exact finite-sample MSE:
\begin{equation}
\operatorname{MSE}_M(\mu)
=\mu^2[z^0]F(z)^M
+\sum_{d\ne0}\frac{[z^d]\mathcal H_M(z)}{d^2}.
\label{eq:exactrisk}
\end{equation}
When $q_-(y)=0$ (unsigned QED), $D=K\ge0$ and Eq.~\eqref{eq:exactrisk} reduces directly to Eq.~\eqref{eq:detfinitemse}.

For large $M$, we extract the required Laurent coefficients by fast Fourier transform on an integer window centered at $Mm_S$, where $m_S=\mathbb E S$ and $v_S=\operatorname{Var}(S)$. Since $S\in\{-1,0,1\}$ obeys $|S-m_S|\le2$, Bernstein's inequality bounds the probability outside $[Mm_S-\Delta_D,Mm_S+\Delta_D]$ by
\begin{equation}
\Pr(|D-Mm_S|\ge\Delta_D)
\le 2\exp\!\left[-\frac{\Delta_D^2}{2Mv_S+4\Delta_D/3}\right].
\label{eq:bernstein}
\end{equation}
For any $\kappa>0$, choosing $\Delta_D\ge\sqrt{2Mv_S\kappa}+4\kappa/3$ ensures $\Delta_D^2\ge\kappa(2Mv_S+4\Delta_D/3)$, bounding the tail probability by $2e^{-\kappa}$. Suppose $|Y|\le Y_{\max}$ and set $Y_0=\max(1,Y_{\max},|\mu|)$. For any $D\ne0$, $|U/D|\le MY_{\max}$ and $|U-\mu D|\le M(Y_{\max}+|\mu|)\le 2MY_0$, so each omitted tail event contributes at most $(MY_{\max}+|\mu|)^2\le 4M^2Y_0^2$ to the MSE, while Fourier aliasing of out-of-window coefficients into $d\ne0$ and $d=0$ adds at most $(4M^2Y_0^2+\mu^2)$ times the same tail probability. Combining both gives a conservative truncation error bound of $16(M+1)^2Y_0^2\cdot 2e^{-\kappa}$. Setting $\kappa=\log[256(M+1)^2Y_0^2/10^{-12}]$ and padding the FFT window for the shifted powers in Eq.~\eqref{eq:H} keeps truncation error below $10^{-12}$ in exact arithmetic. We cross-check the numerical coefficients against exact small-$M$ enumeration and an independent conditional-binomial sum.
\subsection{Calibrated accuracy bounds}
\label{app:method_selection}

\subsubsection{Effective channels and four sectors}

At an evolution CNOT under depolarizing strength $\lambda$, each nonidentity two-qubit Pauli occurs with probability $p_1=\lambda/16$, and the identity occurs with probability $1-15p_1=(1-\lambda)+p_1$. Let $\mathcal U$ be the trivial-syndrome subgroup (which includes $I_4$), carrying total physical weight $p_{\mathcal U}=1-(16-|\mathcal U|)p_1=(1-\lambda)+|\mathcal U|p_1$. Outside $\mathcal U$, the physical distribution is uniform ($p_1$) on every nontrivial coset of $\mathcal U$, so convolving with any inverse supported on $\mathcal U$ whose coefficients sum to one leaves every detected-error probability unchanged at $p_1$ and preserves the total weight $p_{\mathcal U}$ on $\mathcal U$.

We verify that all three restricted inverses yield nonnegative effective weights on $\mathcal U$. First, the conditional inverse~\eqref{eq:conditionalinverse} cancels every nonidentity element of $\mathcal U$, concentrating the entire weight $p_{\mathcal U}$ onto $I_4$. Second, the depolarizing channel has Pauli-Lindblad generator rate $r_P=-\log(1-\lambda)/16>0$ for every $P\ne I_4$ (verified by diagonalizing $\mathcal D_\lambda$, whose eigenvalues on all nonidentity Paulis equal $1-\lambda$); because Pauli superoperators commute, applying the generator inverse~\eqref{eq:generatorinverse} subtracts only the $\mathcal U$ rates, leaving a Pauli-Lindblad exponential with nonnegative rates and hence a stochastic Pauli channel. Third, for the first-order inverse of Papi\v{c} et~al.~\cite[Eq.~(4)]{papic2026}, write $\alpha=1-\lambda$, let $\Delta_I$ denote unit mass on $I_4$, and let $\mathbf 1_{\mathcal U}=\sum_{P\in\mathcal U}\Delta_P$ (which includes $I_4$). Restricted to $\mathcal U$, the physical weights are $\alpha\Delta_I+p_1\mathbf 1_{\mathcal U}$ and the inverse coefficients are $(1+|\mathcal U|p_1)\Delta_I-p_1\mathbf 1_{\mathcal U}$ (putting $1+(|\mathcal U|-1)p_1$ on $I_4$ and $-p_1$ on each $P\in\mathcal U\setminus\{I_4\}$, summing to one). Using $\Delta_I*\mathbf 1_{\mathcal U}=\mathbf 1_{\mathcal U}$ and $\mathbf 1_{\mathcal U}*\mathbf 1_{\mathcal U}=|\mathcal U|\mathbf 1_{\mathcal U}$, their convolution on $\mathcal U$ is
\begin{align}
&\bigl(\alpha\Delta_I+p_1\mathbf 1_{\mathcal U}\bigr)*\bigl((1+|\mathcal U|p_1)\Delta_I-p_1\mathbf 1_{\mathcal U}\bigr)\nonumber\\
&\qquad=\alpha(1+|\mathcal U|p_1)\Delta_I+\lambda p_1\mathbf 1_{\mathcal U}.
\end{align}
Separating $I_4$ from $\mathcal U\setminus\{I_4\}$ gives nonnegative weights $(1-\lambda)(1+|\mathcal U|p_1)+\lambda p_1=p_{\mathcal U}-(|\mathcal U|-1)\lambda p_1$ on $I_4$ and $\lambda p_1$ on each nonidentity $P\in\mathcal U\setminus\{I_4\}$, which sum to $p_{\mathcal U}$ on $\mathcal U$ and to $1$ together with the $(16-|\mathcal U|)p_1$ detected-error weight. In all three cases, every sampled correction lies in $\mathcal U$ and preserves every fault's syndrome, so the positive sampling distribution and the effective signed channel share identical syndrome probabilities.

Each encoded logical Pauli rotation $\exp(-i\theta\overline P/2)$ is compiled as $U_C^\dagger R_Z(\theta)_{q_*}U_C$, where the Clifford basis-change and CNOT ladder $U_C$ satisfies $U_C\overline P U_C^\dagger=Z_{q_*}$ on the pivot qubit $q_*$. Because every logical Pauli $\overline P$ commutes with $S\in\{S_X,S_Z\}$, unitary conjugation preserves commutation:
\begin{equation}
[U_C S U_C^\dagger,Z_{q_*}]=U_C[S,\overline P]U_C^\dagger=0.
\end{equation}
Thus the transported stabilizer $U_C S U_C^\dagger$ commutes with the intermediate non-Clifford $R_Z(\theta)_{q_*}$ rotation for every angle $\theta$ and returns to $S$ after propagating backward through $U_C$. Consequently, each CNOT fault flips a definite two-bit syndrome vector, and independent flips add modulo 2 across the four joint $(S_Z,S_X)$ eigenvalue sectors.

Within each check gadget, propagating independent CNOT Pauli faults through the remaining Clifford gates gives the joint probability distribution $\Pr(\mathbf f,\mathbf m)$ over the two-bit data-syndrome flip $\mathbf f\in\{0,1\}^2$ and the two-bit net ancilla flip $\mathbf m\in\{0,1\}^2$ caused by gadget faults relative to the ideal ancilla outcomes for the incoming sector $\mathbf z\in\{0,1\}^2$ (with $\sum_{\mathbf f,\mathbf m}\Pr(\mathbf f,\mathbf m)=1$). Before readout noise, the check maps incoming sector $\mathbf z$ to outgoing sector $\mathbf z'=\mathbf z\oplus\mathbf f$ (where $\oplus$ denotes bitwise addition modulo 2) and outputs true ancilla bits $\mathbf z\oplus\mathbf m$. Under independent symmetric bit-flip readout error $p$ on the two ancillas, the probability of recording a two-bit outcome $\mathbf r\in\{0,1\}^2$ is $p^{|\mathbf r\oplus\mathbf z\oplus\mathbf m|}(1-p)^{2-|\mathbf r\oplus\mathbf z\oplus\mathbf m|}$, where $|\cdot|$ counts nonzero bits. Defining the full transition probability for recorded outcome $\mathbf r$ as
\begin{equation}
T^{(\mathbf r)}_{\mathbf z\mathbf z'}=\sum_{\mathbf f,\mathbf m:\,\mathbf z'=\mathbf z\oplus\mathbf f}
\Pr(\mathbf f,\mathbf m)\,p^{|\mathbf r\oplus\mathbf z\oplus\mathbf m|}(1-p)^{2-|\mathbf r\oplus\mathbf z\oplus\mathbf m|},
\end{equation}
summing over all outgoing sectors $\mathbf z'$ and all four recorded outcomes $\mathbf r\in\{0,1\}^2$ recovers $\sum_{\mathbf r,\mathbf z'}T^{(\mathbf r)}_{\mathbf z\mathbf z'}=\sum_{\mathbf f,\mathbf m}\Pr(\mathbf f,\mathbf m)[(1-p)+p]^2=1$. Postselection retains only the all-zero recorded syndrome $\mathbf r=00$, giving the unnormalized (postselected) check transfer matrix
\begin{equation}
T_{\mathbf z\mathbf z'}\equiv T^{(00)}_{\mathbf z\mathbf z'}=\sum_{\mathbf f,\mathbf m:\,\mathbf z'=\mathbf z\oplus\mathbf f}
\Pr(\mathbf f,\mathbf m)\,p^{|\mathbf z\oplus\mathbf m|}(1-p)^{2-|\mathbf z\oplus\mathbf m|}.
\label{eq:sector_transfer}
\end{equation}
Because $T_{\mathbf z\mathbf z'}$ discards the three rejected outcomes $\mathbf r\ne00$, its row sum $\sum_{\mathbf z'}T_{\mathbf z\mathbf z'}\le1$ equals the check passing probability from incoming sector $\mathbf z$. Applying the analogous one-ancilla update to the preparation flag, multiplying the unnormalized evolution and check transfer matrices across all rounds, and summing the surviving weights in the $S_Z=+1$ sectors at terminal $Z$ readout yields the total acceptance probability $a$.

To bound the ideal-state weight $a_{\mathrm{id}}$, we multiply the probabilities of trajectories with an identity effective Pauli at every evolution CNOT together with zero-fault or single-harmless-fault events (those preserving the prepared state or acting as a stabilizer on the codespace) and passing readout at every preparation and check gadget. Because the effective channel is stochastic, the accepted unnormalized state decomposes as $\rho_{\mathrm{acc}}=a_{\mathrm{id}}\rho_{\mathrm{id}}+(a-a_{\mathrm{id}})\rho_{\mathrm{err}}$ for a valid density matrix $\rho_{\mathrm{err}}$. Dividing by $a$ and using $|\operatorname{Tr}(O\rho_{\mathrm{err}})-\operatorname{Tr}(O\rho_{\mathrm{id}})|\le 2\|O\|_\infty\le2$ establishes Eq.~\eqref{eq:accepted_bias_bound}:
\begin{align}
|\mu_\infty-\mu_{\mathrm T}|
&=\left(1-\frac{a_{\mathrm{id}}}{a}\right)\left|\operatorname{Tr}(O\rho_{\mathrm{err}})-\mu_{\mathrm T}\right|\nonumber\\
&\le 2\left(1-\frac{a_{\mathrm{id}}}{a}\right)=B.
\end{align}

\subsubsection{Finite-sample bound}

Expanding the MSE relative to $\mu_{\mathrm T}$ around the infinite-sample limit $\mu_\infty$ gives
\begin{align}
\operatorname{MSE}_{\mathrm T}(\widehat\mu_h)
&=\mathbb E\bigl[((\widehat\mu_h-\mu_\infty)+(\mu_\infty-\mu_{\mathrm T}))^2\bigr]\nonumber\\
&=\mathbb E[(\widehat\mu_h-\mu_\infty)^2]+2(\mu_\infty-\mu_{\mathrm T})(\mathbb E\widehat\mu_h-\mu_\infty)\nonumber\\
&\quad+(\mu_\infty-\mu_{\mathrm T})^2\le J_M+2BK_M+B^2,
\end{align}
which is Eq.~\eqref{eq:cert_mse}. We now derive $J_M$ and $K_M$ from $a$, $\Gamma$, and $M$ alone.

In the notation of Appendix~\ref{app:hybrid}, let $m_S=\mathbb E S$ and $v_S=\operatorname{Var}(S)$. Because the effective signed channel is stochastic with accepted weight $\Gamma\mathbb E S$ matching the positive sampling acceptance $a$, we have $m_S=a/\Gamma>0$; since $S^2=|S|$ has mean $a$, $v_S=a-m_S^2$. Also $\Pr(S=-1)=(a-m_S)/2$. For attempt $i$, define $W_{\infty,i}=S_i(Y_i-\mu_\infty)$, so $\mathbb E W_{\infty,i}=\mathbb E[S_iY_i]-\mu_\infty m_S=0$ and $W_\infty=\sum_{i=1}^M W_{\infty,i}=U-\mu_\infty D$. Writing $\mu_-=\mathbb E[Y\mid S=-1]$ (omitted if $\Pr(S=-1)=0$), the identity $|S|=S+2\mathbf 1_{S=-1}$ gives
\begin{equation}
\mathbb E[|S|Y]=\mathbb E[SY]+2\Pr(S=-1)\mu_-=m_S\mu_\infty+(a-m_S)\mu_-.
\end{equation}
Expanding $\mathbb E[W_{\infty,i}^2]=\mathbb E[|S|(Y^2-2\mu_\infty Y+\mu_\infty^2)]$ and using $|Y|\le1$, $|\mu_-|\le1$, and $|\mu_\infty|\le1$ (since the effective channel is stochastic) yields
\begin{align}
\mathbb E[W_{\infty,i}^2]
&\le a(1+\mu_\infty^2)-2\mu_\infty\bigl[m_S\mu_\infty+(a-m_S)\mu_-\bigr]\nonumber\\
&=a+(a-2m_S)\mu_\infty^2-2(a-m_S)\mu_\infty\mu_-\nonumber\\
&\le\max_{0\le u\le1}\bigl\{a+(a-2m_S)u^2+2(a-m_S)u\bigr\}\equiv v_X.
\end{align}
By independence, $\mathbb E[W_\infty^2]\le Mv_X$ and $\mathbb E[(D-Mm_S)^2]=Mv_S$.

Fix any relative slack $\zeta\in(0,1)$ and set $\Delta_\zeta=\zeta Mm_S$. By Bernstein's inequality~\eqref{eq:bernstein}, the tail event $\mathcal E_\zeta=\{|D-Mm_S|>\Delta_\zeta\}$ has probability at most
\begin{equation}
P_\zeta=\min\left\{1,\,2\exp\!\left[-\frac{\Delta_\zeta^2}{2Mv_S+4\Delta_\zeta/3}\right]\right\}.
\end{equation}
On the complementary good event $\mathcal E_\zeta^c$, we have $D\ge(1-\zeta)Mm_S>0$ and $\widehat\mu_h-\mu_\infty=W_\infty/D$, so
\begin{equation}
\mathbb E\bigl[(\widehat\mu_h-\mu_\infty)^2\mathbf 1_{\mathcal E_\zeta^c}\bigr]
\le\frac{\mathbb E[W_\infty^2]}{[(1-\zeta)Mm_S]^2}
\le\frac{v_X}{M(1-\zeta)^2 m_S^2}.
\end{equation}
On $\mathcal E_\zeta$, any nonzero integer denominator has $|D|\ge1$ and $|U|\le M$, giving $|\widehat\mu_h-\mu_\infty|\le M+1$ for all signs of $D$ (including $D=0$, where $|0-\mu_\infty|\le1\le M+1$). Combining both events yields
\begin{equation}
J_M=\frac{v_X}{M(1-\zeta)^2 m_S^2}+(M+1)^2 P_\zeta.
\end{equation}

To bound $|\mathbb E[\widehat\mu_h-\mu_\infty]|$, subtract the zero-mean variable $W_\infty/(Mm_S)$:
\begin{equation}
\mathbb E[\widehat\mu_h-\mu_\infty]
=\mathbb E\!\left[\widehat\mu_h-\mu_\infty-\frac{W_\infty}{Mm_S}\right].
\end{equation}
On $\mathcal E_\zeta^c$, $\frac{W_\infty}{D}-\frac{W_\infty}{Mm_S}=\frac{W_\infty(Mm_S-D)}{D\,Mm_S}$. Using $D\ge(1-\zeta)Mm_S$ and the Cauchy--Schwarz inequality gives
\begin{align}
\left|\mathbb E\!\left[\left(\frac{W_\infty}{D}-\frac{W_\infty}{Mm_S}\right)\mathbf 1_{\mathcal E_\zeta^c}\right]\right|
&\le\frac{\sqrt{\mathbb E[W_\infty^2]\,\mathbb E[(D-Mm_S)^2]}}{(1-\zeta)(Mm_S)^2}\nonumber\\
&\le\frac{\sqrt{v_X v_S}}{M(1-\zeta)m_S^2}.
\end{align}
On $\mathcal E_\zeta$, $|W_{\infty,i}|=|S_i(Y_i-\mu_\infty)|\le2$ implies $|W_\infty|/(Mm_S)\le2/m_S$, so $|\widehat\mu_h-\mu_\infty-W_\infty/(Mm_S)|\le M+1+2/m_S$. Combining both events establishes
\begin{equation}
K_M=\frac{\sqrt{v_X v_S}}{M(1-\zeta)m_S^2}+\left(M+1+\frac{2}{m_S}\right)P_\zeta.
\end{equation}
Numerically, we minimize Eq.~\eqref{eq:cert_mse} over $\zeta\in\{1/40,2/40,\ldots,19/40\}$ at each integer attempt count.

\subsubsection{Check-interval scaling}

With ideal preparation, checks, and readout under the conditional inverse, every single nonidentity effective error carries a nontrivial syndrome. Starting in the codespace, a faulty trajectory can pass interval $j$ only if at least two evolution errors occur. Let $e_\ell$ be the nonidentity effective error probability at location $\ell$, and set $L_j=\sum_{\ell\in j}e_\ell<1$. By a union bound over single-location faults, the probability of zero errors in interval $j$ is at least $1-L_j$, whereas summing over all unordered location pairs bounds the probability of two or more errors by $\sum_{\ell<\ell'}e_\ell e_{\ell'}\le\frac12(\sum_{\ell\in j}e_\ell)^2=L_j^2/2$. Since the acceptance probability of interval $j$ is at least the zero-error probability $1-L_j$, the conditional probability that an accepted interval $j$ contains an error is at most $L_j^2/[2(1-L_j)]$.

Because ideal checks project back into the codespace, intervals are independent, so by a union bound the probability that at least one accepted interval contains an error is at most $\sum_j L_j^2/[2(1-L_j)]$. Since outcomes lie in $[-1,1]$, the absolute bias is at most twice this faulty-trajectory probability (canceling the factor of $1/2$), yielding
\begin{equation}
B\le\sum_j\frac{L_j^2}{1-L_j}
\le\frac{\max_j L_j}{1-\max_j L_j}\sum_j L_j.
\label{eq:ideal_pair_bound}
\end{equation}
For local Hamiltonians with $O(nk_{\mathrm{chk}})$ evolution CNOTs per $k_{\mathrm{chk}}$-step interval and $O(ns)$ overall, $e_\ell=O(\delta)$ gives $\max_j L_j=O(\delta nk_{\mathrm{chk}})$ and $\sum_j L_j=O(\delta ns)$, so $B=O(\delta^2 n^2 s k_{\mathrm{chk}})$ when $\max_j L_j\ll1$. Holding bare exposure $\delta C_b\propto\delta ns$ fixed reduces this to $O(k_{\mathrm{chk}}/s)$ as $s$ grows at fixed $k_{\mathrm{chk}}$.
\section{Additional noise channels}
\label{app:nonpauli}

\subsection{Infidelity matching, dephasing, and correlated noise}

For a quantum channel $\mathcal E(\rho)=\sum_j K_j\rho K_j^\dagger$ on a Hilbert space of dimension $d_{\mathrm H}$, the average gate fidelity over Haar-random pure states is $F_{\mathrm{avg}}=\int d\psi\,\langle\psi|\mathcal E(|\psi\rangle\langle\psi|)|\psi\rangle=\sum_j\operatorname{Tr}[(K_j\otimes K_j^\dagger)\int d\psi\,(|\psi\rangle\langle\psi|)^{\otimes 2}]$. Using the standard second-moment Haar integral $\int d\psi\,(|\psi\rangle\langle\psi|)^{\otimes 2}=(I+\mathrm{SWAP})/[d_{\mathrm H}(d_{\mathrm H}+1)]$~\cite{nielsen2012} together with $\operatorname{Tr}[(K_j\otimes K_j^\dagger)I]=|\operatorname{Tr}(K_j)|^2$ and $\sum_j\operatorname{Tr}[(K_j\otimes K_j^\dagger)\mathrm{SWAP}]=\sum_j\operatorname{Tr}(K_j K_j^\dagger)=d_{\mathrm H}$ yields
\begin{equation}
F_{\mathrm{avg}}=\frac{d_{\mathrm H}F_e+1}{d_{\mathrm H}+1},\qquad
F_e=\frac1{d_{\mathrm H}^2}\sum_j|\operatorname{Tr}(K_j)|^2,
\end{equation}
where $F_e$ is the entanglement fidelity. The mean gate infidelity is therefore $\delta=1-F_{\mathrm{avg}}=\frac{d_{\mathrm H}}{d_{\mathrm H}+1}(1-F_e)$, which for two-qubit CNOT noise ($d_{\mathrm H}=4$) gives $\delta=\frac45(1-F_e)$.

For any two-qubit Pauli channel $\mathcal E(\rho)=\sum_P p_P P\rho P$, the Kraus operators $K_P=\sqrt{p_P}P$ are traceless except for $P=I_4$ ($\operatorname{Tr}(I_4)=4$), so $F_e=p_{II}$ and $\delta=\frac45(1-p_{II})$. The depolarizing channel has $p_{II}=1-15\lambda/16$; dephasing applies independent $Z$ errors of probability $\lambda/2$ to both CNOT qubits, giving $p_{II}=(1-\lambda/2)^2$; and the correlated Pauli model shifts probability $\lambda$ from $II$ onto $ZZ$ inside the depolarizing mixture, giving $p_{II}=1-31\lambda/16$. Substituting into $\delta=\frac45(1-p_{II})$ yields
\begin{equation}
\delta_{\mathrm{dep}}=\frac34\lambda,\quad
\delta_{\mathrm{ph}}=\frac45\!\left(\lambda-\frac{\lambda^2}{4}\right),\quad
\delta_{ZZ}=\frac{31}{20}\lambda,
\end{equation}
which we invert to compare channels at matched local infidelity $\delta$.

\subsection{Amplitude damping and relaxation}

Single-qubit amplitude damping with decay probability $\eta$ acts via $K_0=|0\rangle\langle0|+\sqrt{1-\eta}|1\rangle\langle1|$ and $K_1=\sqrt{\eta}|0\rangle\langle1|$~\cite{nielsen2012}. Pure amplitude damping applies $\eta=\lambda$ to both qubits after each CNOT. Thermal relaxation composes amplitude damping with pure dephasing $\mathcal D_\chi(\rho)=\frac{1+\chi}{2}\rho+\frac{1-\chi}{2}Z\rho Z$, mapping the Bloch vector $(x,y,z)$ according to
\begin{equation}
(x,y,z)\mapsto
\left(\sqrt{1-\eta}\chi x,\sqrt{1-\eta}\chi y,(1-\eta)z+\eta\right).
\end{equation}
For a relative duration $\tau$, we set
\begin{equation}
\eta=1-e^{-\lambda\tau},\qquad
\chi=e^{-\lambda\tau(T_1/T_2-1/2)},
\end{equation}
where $T_2/T_1=0.8$ and $\lambda=t_{\mathrm{cx}}/T_1$ for CNOT duration $t_{\mathrm{cx}}$. The same channel acts during scheduled idles with their respective durations. Composing the Kraus operators of $\mathcal D_\chi$ ($\sqrt{(1\pm\chi)/2}$ times $I,Z$) with $K_0,K_1$ gives four Kraus operators whose squared traces sum to $\frac{1+\chi}{2}(1+\sqrt{1-\eta})^2+\frac{1-\chi}{2}(1-\sqrt{1-\eta})^2=2-\eta+2\sqrt{1-\eta}\chi$, yielding single-qubit entanglement fidelity
\begin{equation}
F_{e,1}=\frac{2-\eta+2\sqrt{1-\eta}\chi}{4}.
\end{equation}
For independent relaxation on both CNOT qubits, Kraus traces factorize across tensor products, so $F_e=F_{e,1}^2$ and $\delta=\frac45(1-F_{e,1}^2)$.

Let $\mathcal E_{\eta,\chi}$ denote the combined relaxation channel, $\mathcal I$ the identity channel, $\mathcal Z(\rho)=Z\rho Z$, and $\mathcal R_0(\rho)=|0\rangle\langle0|\operatorname{Tr}\rho$ the ideal reset. Writing the inverse ansatz $\mathcal E_{\eta,\chi}^{-1}=\alpha_{\eta,\chi}\mathcal I+\beta_{\eta,\chi}\mathcal Z+c_{\mathrm{rst}}\mathcal R_0$, trace preservation requires $\alpha_{\eta,\chi}+\beta_{\eta,\chi}+c_{\mathrm{rst}}=1$. Since $\mathcal I$ fixes $(x,y,z)$, $\mathcal Z$ maps $(x,y,z)\mapsto(-x,-y,z)$, and $\mathcal R_0$ maps $(x,y,z)\mapsto(0,0,1)$, inverting the Bloch-vector map requires $(\alpha_{\eta,\chi}+\beta_{\eta,\chi})(1-\eta)=1$, $(\alpha_{\eta,\chi}+\beta_{\eta,\chi})\eta+c_{\mathrm{rst}}=0$, and $(\alpha_{\eta,\chi}-\beta_{\eta,\chi})\chi\sqrt{1-\eta}=1$. Solving these linear equations for $\eta<1$ and $\chi>0$ yields
\begin{align}
\mathcal E_{\eta,\chi}^{-1}
&=\alpha_{\eta,\chi}\mathcal I+\beta_{\eta,\chi}\mathcal Z
-\frac{\eta}{1-\eta}\mathcal R_0,\label{eq:ADinverse}\\
\alpha_{\eta,\chi},\,\beta_{\eta,\chi}
&=\frac12\left(\frac{1}{1-\eta}
\pm\frac{1}{\chi\sqrt{1-\eta}}\right).
\end{align}
Because $\alpha_{\eta,\chi}>0$ always, we have $|\alpha_{\eta,\chi}|+|\beta_{\eta,\chi}|=\alpha_{\eta,\chi}+\beta_{\eta,\chi}=(1-\eta)^{-1}$ when $\beta_{\eta,\chi}\ge0$ and $|\alpha_{\eta,\chi}|+|\beta_{\eta,\chi}|=\alpha_{\eta,\chi}-\beta_{\eta,\chi}=(\chi\sqrt{1-\eta})^{-1}$ when $\beta_{\eta,\chi}<0$. Collecting the coefficients of identical operations before taking absolute values therefore yields the combined single-qubit quasiprobability norm
\begin{equation}
\gamma_{\mathrm{cmb}}
=\max\left\{\frac{1}{1-\eta},
\frac{1}{\chi\sqrt{1-\eta}}\right\}
+\frac{\eta}{1-\eta}.
\end{equation}
For pure amplitude damping ($\chi=1$), $(1-\eta)^{-1}\ge(1-\eta)^{-1/2}$, so this reduces to $(1+\eta)/(1-\eta)$. Since both qubits of each CNOT experience independent relaxation, the gate contributes $\gamma_{\mathrm{cmb}}^2$ to the circuit-wide norm, while each idle contributes $\gamma_{\mathrm{cmb}}$ evaluated at its own duration.

The corresponding positive (absolute-weight) correction channel is $\mathcal E_{\eta,\chi,\mathrm{abs}}=(|\alpha_{\eta,\chi}|\mathcal I+|\beta_{\eta,\chi}|\mathcal Z+\frac{\eta}{1-\eta}\mathcal R_0)/\gamma_{\mathrm{cmb}}$, which samples the reset with probability $\eta/[(1-\eta)\gamma_{\mathrm{cmb}}]$. On the transverse Bloch components $(x,y)$, $\mathcal I$ acts as $+1$, $\mathcal Z$ as $-1$, and $\mathcal R_0$ as $0$, so the transverse multiplier is $(|\alpha_{\eta,\chi}|-|\beta_{\eta,\chi}|)/\gamma_{\mathrm{cmb}}=\min\{(1-\eta)^{-1},(\chi\sqrt{1-\eta})^{-1}\}/\gamma_{\mathrm{cmb}}$ (verified in both sign regimes of $\beta_{\eta,\chi}$). These expressions determine the sampled observable variance, while the signed inverse preserves exact cancellation of the calibrated noise channel.
\section{Readout, scaling, and reset errors}
\label{app:hardware}

\subsection{Readout errors and abort cost}

For a check measuring $n_{\mathrm{anc}}$ ancillas ($n_{\mathrm{anc}}=2$ for a full syndrome round and $n_{\mathrm{anc}}=1$ for the preparation flag), let $\mathcal J_{\mathbf z}$ be the unnormalized data-qubit operation corresponding to the true syndrome string $\mathbf z\in\{0,1\}^{n_{\mathrm{anc}}}$, including CNOT faults inside the gadget. Under independent symmetric bit-flip assignment error $p$ on each ancilla measurement, a true syndrome $\mathbf z$ is recorded as the all-zero passing string $\mathbf r=\mathbf 0$ if and only if each of the $|\mathbf z|$ nonzero bits flips while the remaining $n_{\mathrm{anc}}-|\mathbf z|$ bits do not, which occurs with probability $p^{|\mathbf z|}(1-p)^{n_{\mathrm{anc}}-|\mathbf z|}$. Summing over all true syndromes yields the unnormalized (postselected) accepted map
\begin{equation}
\mathcal J_p=\sum_{\mathbf z\in\{0,1\}^{n_{\mathrm{anc}}}}
p^{|\mathbf z|}(1-p)^{n_{\mathrm{anc}}-|\mathbf z|}\mathcal J_{\mathbf z}.
\label{eq:recorded_check}
\end{equation}
As in Appendix~\ref{app:method_selection}, summing the analogous maps over all $2^{n_{\mathrm{anc}}}$ recorded strings $\mathbf r$ recovers the trace-preserving sum $\sum_{\mathbf z}\mathcal J_{\mathbf z}$, whereas keeping only $\mathbf r=\mathbf 0$ gives the accepted branch. Propagating Eq.~\eqref{eq:recorded_check} without intermediate renormalization yields the survival probability $P_{\mathrm{sur},j}$ in Eq.~\eqref{eq:abortcnot} directly as the trace after round $j$ (averaged over positive PEC weights for hybrids), and terminal $Z$ readout verifies $S_Z$ parity.

Let $a_0$ and $a_p$ denote the final acceptance probabilities at assignment error $0$ and $p$, respectively, across a schedule recording $N_{\mathrm{bit}}=1+2R$ ancilla bits in total. Passing all checks with every true syndrome trivial requires an accepted trajectory at $p=0$ together with error-free reporting of all $N_{\mathrm{bit}}$ bits, which has probability $a_0(1-p)^{N_{\mathrm{bit}}}$. The fraction of accepted runs containing at least one missed flag or syndrome is therefore $1-a_0(1-p)^{N_{\mathrm{bit}}}/a_p$.

In the zero-gate-noise limit, every true syndrome is trivial, so passing the preparation flag gives $P_{\mathrm{sur},0}=1-p$ and passing each subsequent two-ancilla round multiplies survival by $(1-p)^2$, yielding $P_{\mathrm{sur},j}=(1-p)^{1+2j}$ and final acceptance $a_p=(1-p)^{1+2R}$. If every stage after preparation uses $\Delta C$ CNOTs, substituting $P_{\mathrm{sur},j-1}=(1-p)^{2j-1}$ into Eq.~\eqref{eq:abortcnot} and summing the finite geometric series for $0<p<1$ yields
\begin{align}
\overline C&=C_{\mathrm{pre}}+\Delta C\sum_{j=1}^{R}(1-p)^{2j-1}\nonumber\\
&=C_{\mathrm{pre}}+\Delta C(1-p)\frac{1-(1-p)^{2R}}{1-(1-p)^2}.
\label{eq:readout_zero_noise}
\end{align}
Because the accepted state remains ideal at zero gate noise, substituting into Eq.~\eqref{eq:ratio} gives $r=\overline C/(C_b a_p)$; as $R$ grows, $\overline C$ approaches a finite constant while $1/a_p=(1-p)^{-(1+2R)}$ grows exponentially.

\subsection{Flagged checks and ideal-gadget bound}

The flagged final $S_X$ check prepares ancilla $q_a$ in $|+\rangle$ and flag $q_f$ in $|0\rangle$, applies $\mathrm{CNOT}_{q_a\to q_f}$, couples $q_a$ to all $N$ data qubits via $\mathrm{CNOT}_{q_a\to j}$, repeats $\mathrm{CNOT}_{q_a\to q_f}$, and postselects on $X_{q_a}=+1$ and $Z_{q_f}=0$ ($N+2$ CNOTs, since the two flag CNOTs cancel ideally). Measuring the data qubits in the $Z$ basis simultaneously yields the observable and the $S_Z$ parity; because $S_X$ and $S_Z$ commute, the ideal accepted $Z$-basis distribution matches that of a full check round. An $X$ error on $q_a$ between the flag CNOTs can propagate to multiple data qubits, but flips $q_f$ and is detected. Exhaustive enumeration of every nonidentity two-qubit Pauli fault at each CNOT finds zero harmful undetected single faults (120 at $N=6$, 150 at $N=8$), and likewise zero for unrouted preparation and full syndrome checks.

In the ideal-gadget control, we turn off depolarizing noise on all $C_{\mathrm{pc}}$ preparation and check CNOTs while keeping evolution noise fixed. Letting $p_{\mathrm{cln}}=(1-15\lambda/16)^{C_{\mathrm{pc}}}$ be the probability that all gadget CNOTs are fault-free and $(a_{\mathrm{cln}},\mu_{\mathrm{cln}})$ the acceptance and conditional mean in the clean-gadget control, the accepted physical ensemble contains weight $p_{\mathrm{cln}}a_{\mathrm{cln}}$ of fault-free-gadget trajectories (conditional mean $\mu_{\mathrm{cln}}$) and remaining weight $a-p_{\mathrm{cln}}a_{\mathrm{cln}}$ of faulty-gadget trajectories (conditional mean $\mu_{\mathrm{bad}}\in[-1,1]$, since $\|O\|_\infty\le1$). Writing $\mu_d=(p_{\mathrm{cln}}a_{\mathrm{cln}}/a)\mu_{\mathrm{cln}}+(1-p_{\mathrm{cln}}a_{\mathrm{cln}}/a)\mu_{\mathrm{bad}}$ and using $|\mu_{\mathrm{bad}}-\mu_{\mathrm{cln}}|\le2$ yields
\begin{equation}
|\mu_d-\mu_{\mathrm{cln}}|
\le 2\left(1-\frac{p_{\mathrm{cln}}a_{\mathrm{cln}}}{a}\right),
\label{eq:clean_bound}
\end{equation}
which evaluates (rounded upward) to $0.00856$ for XXZ and $0.00331$ for the fermion ring for unsigned QED at the Table~\ref{tab:costs} settings ($p=0$).

\subsection{Gate scaling and six-spin costs}

Consider even $n\ge4$ ($N=n+2$ Iceberg data qubits), $s$ symmetric second-order Trotter steps, and a full syndrome check every $k_{\mathrm{chk}}$ steps including a terminal check ($R=\lceil s/k_{\mathrm{chk}}\rceil$ rounds). Flagged preparation ($N+1=n+3$ CNOTs) and $R$ check rounds ($2N=2(n+2)$ CNOTs each) contribute $C_{\mathrm{pc}}=n+3+2(n+2)R$ CNOTs.

To derive the evolution rotation counts in Table~\ref{tab:scaling}, partition a Hamiltonian into $M_{\mathrm{grp}}$ commuting term groups $G_0,\ldots,G_{M_{\mathrm{grp}}-1}$ with single-pass CNOT counts $C_{\mathrm{grp},0},\ldots,C_{\mathrm{grp},M_{\mathrm{grp}}-1}$. One symmetric second-order Trotter step applies the half-steps $G_0(\Delta t/2),\ldots,G_{M_{\mathrm{grp}}-2}(\Delta t/2)$, the center step $G_{M_{\mathrm{grp}}-1}(\Delta t)$, and the reversed half-steps $G_{M_{\mathrm{grp}}-2}(\Delta t/2),\ldots,G_0(\Delta t/2)$. Merging adjacent half-steps of $G_0$ across the $s-1$ interior step boundaries leaves $G_0$ executed $s+1$ times, each interior group $G_1,\ldots,G_{M_{\mathrm{grp}}-2}$ executed $2s$ times, and the center group $G_{M_{\mathrm{grp}}-1}$ executed $s$ times:
\begin{equation}
C_{\mathrm{rot}}=(s+1)C_{\mathrm{grp},0}
+2s\sum_{j=1}^{M_{\mathrm{grp}}-2}C_{\mathrm{grp},j}
+sC_{\mathrm{grp},M_{\mathrm{grp}}-1}.
\label{eq:trotter_crot}
\end{equation}
A Pauli rotation of weight $w$ uses $2(w-1)$ CNOTs, and an even-$n$ chain has $n/2$ even bonds and $n/2-1$ odd bonds. Evaluating Eq.~\eqref{eq:trotter_crot} for each model yields Table~\ref{tab:scaling}:

For XXZ ($M_{\mathrm{grp}}=2$: even bonds $G_0$, odd bonds $G_1$), every bond carries three weight-two terms ($XX,YY,ZZ$), costing $3\times2=6$ CNOTs per bond in both bare and encoded circuits. Thus $C_{\mathrm{grp},0}=6(n/2)=3n$ and $C_{\mathrm{grp},1}=6(n/2-1)=3n-6$, giving $C_b=C_d-C_{\mathrm{pc}}=(s+1)(3n)+s(3n-6)=(6n-6)s+3n$.

For TFIM ($M_{\mathrm{grp}}=2$: $n$ single-site $Z$ fields $G_0$, $n-1$ $XX$ bonds $G_1$), the bond group costs $C_{\mathrm{grp},1}=2(n-1)$ in both circuits, while the fields cost $C_{\mathrm{grp},0}^{(b)}=0$ in the bare circuit and $C_{\mathrm{grp},0}^{(d)}=2n$ under Iceberg encoding (each $\overline Z_j=Z_jZ_z$ has weight two). Substituting into Eq.~\eqref{eq:trotter_crot} gives $C_b=(2n-2)s$ and $C_d-C_{\mathrm{pc}}=(s+1)(2n)+s(2n-2)=(4n-2)s+2n$.

For the spinless fermion ring ($M_{\mathrm{grp}}=3$: even bonds $G_0$, odd bonds $G_1$, boundary group $G_2$), the bulk bond groups match XXZ ($C_{\mathrm{grp},0}=3n$, $C_{\mathrm{grp},1}=3n-6$ in both circuits). The boundary group $H_{\mathrm b}$ contains two weight-$n$ Jordan--Wigner strings ($X_0 Z_1\cdots Z_{n-2} X_{n-1}$ and $Y_0 Z_1\cdots Z_{n-2} Y_{n-1}$) plus $Z_0 Z_{n-1}$. In the bare circuit, this costs $C_{\mathrm{grp},2}^{(b)}=2(n-1)+2(n-1)+2=4n-2$, giving $C_b=(s+1)(3n)+2s(3n-6)+s(4n-2)=(13n-14)s+3n$. Under Iceberg encoding, because $n-2$ is even, all parity-qubit factors cancel in the logical boundary strings; multiplying by $S_Z=Z^{\otimes(n+2)}$ cancels all $n-2$ interior $Z_j$ factors and reduces each string to physical weight four ($Y_0Y_{n-1}Z_xZ_z$ and $X_0X_{n-1}Z_xZ_z$, costing $2(4-1)=6$ CNOTs each) plus $Z_0Z_{n-1}$ (2 CNOTs), so $C_{\mathrm{grp},2}^{(d)}=6+6+2=14$. Substituting into Eq.~\eqref{eq:trotter_crot} yields $C_d-C_{\mathrm{pc}}=(s+1)(3n)+2s(3n-6)+14s=(9n+2)s+3n$. These closed-form expressions match the compiled counts exactly across all 270 tested combinations of model, width, depth, and check interval.

\begin{table}[t]
\centering
\caption{All-to-all CNOT counts for even $n\geq4$ and $s$ Trotter steps. $C_{\mathrm{pc}}=n+3+2(n+2)\lceil s/k_{\mathrm{chk}}\rceil$ accounts for preparation and checks.}
\label{tab:scaling}
\small
\begin{tabular}{@{}lcc@{}}
\toprule
Model & $C_b$ & $C_d-C_{\mathrm{pc}}$\\
\midrule
XXZ & $(6n-6)s+3n$ & $(6n-6)s+3n$\\
Fermion ring & $(13n-14)s+3n$ & $(9n+2)s+3n$\\
TFIM & $(2n-2)s$ & $(4n-2)s+2n$\\
\bottomrule
\end{tabular}
\end{table}

Since $C_{\mathrm{pc}}=2ns/k_{\mathrm{chk}}+O(n+s)$, dividing $C_d$ by $C_b$ at fixed $k_{\mathrm{chk}}$ as $n,s\to\infty$ gives the asymptotic overheads $\Om\to(6+2/k_{\mathrm{chk}})/6=1+1/(3k_{\mathrm{chk}})$ (XXZ), $(9+2/k_{\mathrm{chk}})/13$ (fermion ring), and $(4+2/k_{\mathrm{chk}})/2=2+1/k_{\mathrm{chk}}$ (TFIM), implying $\lambda_*=\Lam_*/C_b=O((ns)^{-1})$ whenever $\Om\in(1,5)$.

To derive the leading-order depolarizing bias scaling with ideal readout, let $a_{\ell P}$ and $\tilde\mu_{\ell P}$ be the acceptance probability and unnormalized observable expectation conditioned on a single nonidentity Pauli $P$ at CNOT $\ell$. The zero-fault trajectory occurs with probability $p_{\mathrm{nf}}=(1-15\lambda/16)^{C_d}$ (contributing $\mu_{\mathrm T}p_{\mathrm{nf}}$ to the accepted numerator and $p_{\mathrm{nf}}$ to the denominator), each single fault $(P,\ell)$ occurs with probability $(\lambda/16)(1-15\lambda/16)^{C_d-1}$, and multi-fault trajectories have total probability $O((\lambda C_d)^2)$. Subtracting $\mu_{\mathrm T}$ times the denominator from the numerator eliminates the zero-fault term:
\begin{align}
\mu_d-\mu_{\mathrm T}
&=\frac{\frac{\lambda}{16}\!\left(1-\frac{15\lambda}{16}\right)^{C_d-1}\!\sum_{\ell,P\ne I_4}(\tilde\mu_{\ell P}-a_{\ell P}\mu_{\mathrm T})}{1+O(\lambda C_d)}\nonumber\\
&\quad+O((\lambda C_d)^2)\nonumber\\
&=\frac{\lambda}{16}\sum_{\ell,P\ne I_4}\left(\tilde\mu_{\ell P}-a_{\ell P}\mu_{\mathrm T}\right)+O((\lambda C_d)^2).
\end{align}
Because $|\tilde\mu_{\ell P}-a_{\ell P}\mu_{\mathrm T}|\le 2a_{\ell P}$ for $\|O\|_\infty\le1$, the first-order bias is bounded by $O(\lambda C_d)=O(\lambda ns)$, remaining $O(\lambda C_b)$ at fixed bare exposure without decaying with $n$. Table~\ref{tab:six_spin} lists six-spin polarization target costs at converged depths $s=128$ (XXZ), $32$ (fermion ring), and $64$ (TFIM).

\begin{table}[t]
\centering
\caption{Six-spin CNOT costs in millions for polarization RMSE 0.01. All rows use full-circuit charging and ideal syndrome assignment. Exposure is $\delta C_b$.}
\label{tab:six_spin}
\small
\begin{tabular}{@{}lrrr@{}}
\toprule
Model and noise condition & PEC & Hybrid & PEC/hybrid\\
\midrule
XXZ, fixed infidelity & 2,445 & 148 & 16.5\\
XXZ, fixed exposure & 279 & 56.4 & 4.94\\
Fermion ring, fixed infidelity & 127 & 27.7 & 4.59\\
Fermion ring, fixed exposure & 45.7 & 18.8 & 2.44\\
TFIM, fixed infidelity & 2.29 & 5.64 & 0.406\\
TFIM, fixed exposure & 1.51 & 3.78 & 0.398\\
\bottomrule
\end{tabular}
\end{table}

\subsection{Imperfect resets in PEC}

For pure amplitude damping ($\chi=1$) in Eq.~\eqref{eq:ADinverse}, suppose an attempted reset prepares $|1\rangle$ with error probability $p_{\mathrm{rst}}$, implementing $\tilde{\mathcal R}_0=(1-p_{\mathrm{rst}})\mathcal R_0+p_{\mathrm{rst}}\mathcal R_1$, where $\mathcal R_1(\rho)=|1\rangle\langle1|\operatorname{Tr}\rho$. Holding the nominal PEC weights fixed replaces $-\frac{\eta}{1-\eta}\mathcal R_0$ by $-\frac{\eta}{1-\eta}\tilde{\mathcal R}_0$, perturbing the local inverse by $-p_{\mathrm{rst}}\frac{\eta}{1-\eta}(\mathcal R_1-\mathcal R_0)$. Since $\gamma_{\mathrm{cmb}}=(1+\eta)/(1-\eta)$ at $\chi=1$, the reset branch is sampled on each corrected qubit with probability $\frac{\eta/(1-\eta)}{(1+\eta)/(1-\eta)}=\frac{\eta}{1+\eta}$, so an unencoded attempt with $2C_b$ noisy single-qubit sites executes $2C_b\eta/(1+\eta)$ resets on average. On four-spin XXZ at $\delta=3\times10^{-4}$ (1.74 resets per attempt), a 1\% reset error shifts polarization by $-6.03\times10^{-4}$ and moves RMSE at $10^8$ CNOTs only from 0.08168 to 0.08172.
\section{Supplementary numerical results}
\label{app:supplementary}
\setcounter{figure}{0}
\renewcommand{\thefigure}{S\arabic{figure}}
\renewcommand{\theHfigure}{S.\arabic{figure}}

This appendix collects the supporting multi-channel, alternative-code, equal-budget, parameter-scan, qDrift, held-out selection, finite-sample verification, and calibration figures referenced in Sections~\ref{sec:stage1}--\ref{sec:stage4}.

\subsection{Channels, codes, and qDrift}

\begin{figure*}[tp]
\centering
\includegraphics[width=0.88\textwidth]{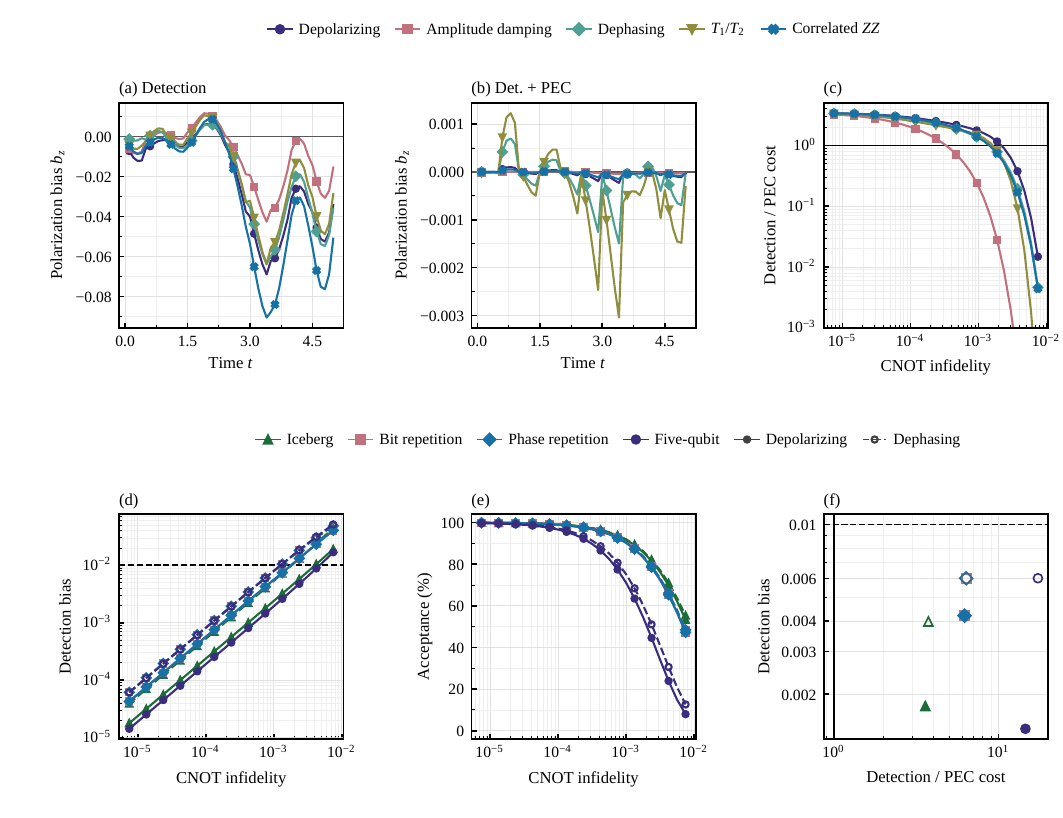}
\caption{Noise and code dependence, evaluated relative to the noiseless circuit. (a,b) Polarization bias for the four-spin TFIM at a CNOT infidelity of $7.5\times10^{-4}$. (c) QED-to-PEC variance ratios at matched infidelity. (d--f) Bias, acceptance, and variance cost for four detection codes in the two-spin TFIM under depolarizing (solid) and dephasing (dashed) noise.}
\label{fig:noise}
\end{figure*}

\begin{figure*}[t]
\centering
\includegraphics[width=0.5\textwidth]{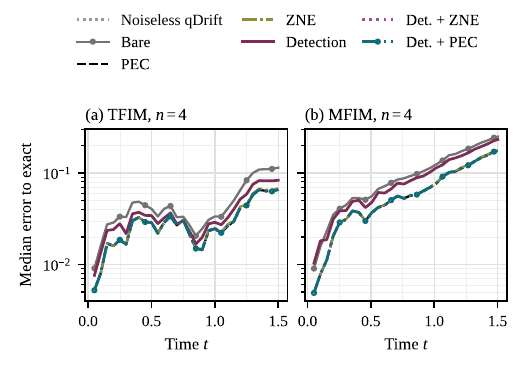}
\caption{qDrift bias relative to exact evolution for the four-spin TFIM and MFIM across 32 circuits per model at $\lambda=10^{-3}$. Curves show median absolute errors, including the approximation error of the noiseless qDrift reference (ZNE means zero-noise extrapolation).}
\label{fig:qdrift}
\end{figure*}

Figure~\ref{fig:noise} compares five physical noise channels at matched local CNOT infidelity $\delta$ (360 final-time observable estimates per strength on three- to six-spin TFIM and MFIM, using the combined thermal-relaxation inverse of Appendix~\ref{app:nonpauli}) and four detection codes on two-spin TFIM at $t=1$ (25 strengths under depolarizing and dephasing noise). Improving the thermal-relaxation PEC decomposition from the product inverse to $\gamma_{\mathrm{cmb}}$ lowers the median PEC target cost at $\delta=7.5\times10^{-4}$ by 35.9\% (from $2.35\times10^7$ to $1.50\times10^7$ CNOTs) and the full-hybrid cost by 73.6\% (from $8.90\times10^9$ to $2.35\times10^9$), shifting the variance crossover to higher infidelity without changing residual QED bias. Figure~\ref{fig:qdrift} evaluates 32 randomly sampled qDrift circuits per Hamiltonian (four-spin TFIM and MFIM, $\lambda=10^{-3}$, infinite-shot expectations) alongside zero-noise extrapolation (ZNE) with CNOT-folding factors 1, 3, and 5~\cite{giurgica2020}. The sampled product formula introduces an algorithmic approximation error even without physical noise; error cancellation brings the mitigated error close to the noiseless qDrift reference without removing it (at isolated times such as $t=0.55$ for TFIM, partial cancellation between residual physical noise and algorithmic error yields 0.021869 versus 0.021974 for the noiseless reference).

\subsection{Equal-budget and parameter scans}

\begin{figure*}[tp]
\centering
\includegraphics[width=0.92\textwidth]{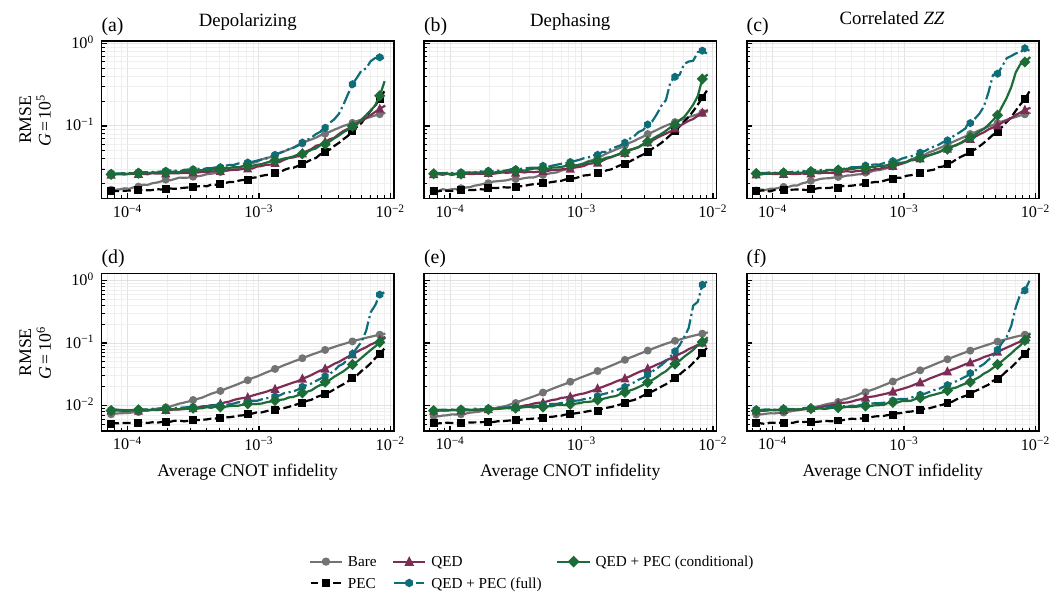}
\caption{RMSE at equal CNOT budgets across the 90 benchmark cases, relative to the noiseless Trotter circuit. Columns correspond to the three Pauli noise channels, and rows show budgets of $10^5$ and $10^6$ CNOTs per setting, estimated from 1024 Monte Carlo trials per point across 62 strengths.}
\label{fig:budgets}
\end{figure*}

\begin{figure*}[tp]
\centering
\includegraphics[width=0.92\textwidth]{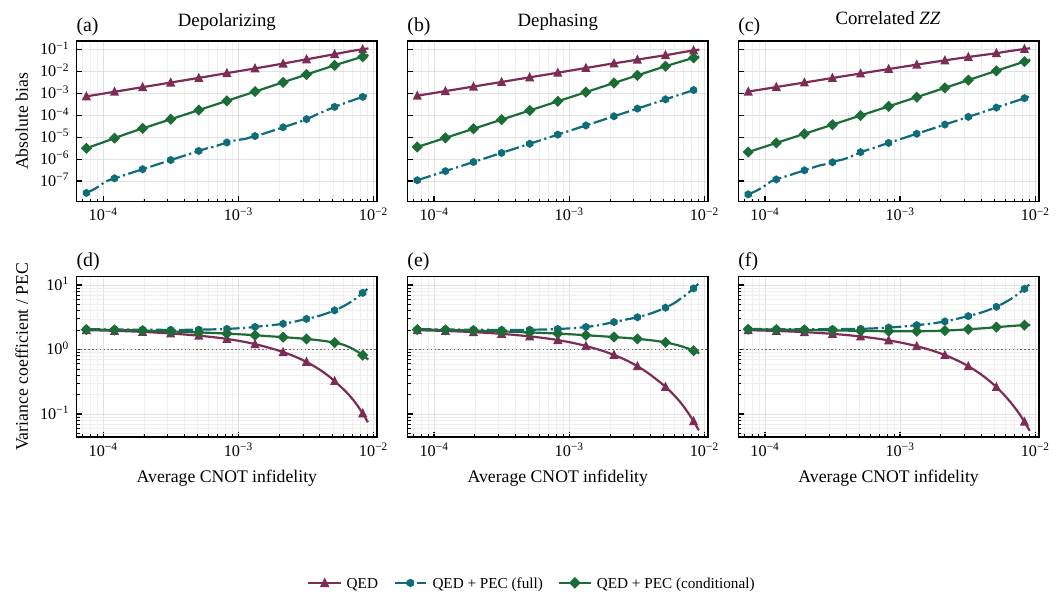}
\caption{Bias and variance in the 90-case finite-budget benchmark. (a--c) Median absolute bias relative to the noiseless Trotter circuit, plotted on a scale that is linear below $10^{-7}$. (d--f) Variance coefficients relative to unencoded PEC. Preparation and check noise is left uncorrected in both hybrids.}
\label{fig:biasvariance}
\end{figure*}

\begin{figure*}[tp]
\centering
\includegraphics[width=0.92\textwidth]{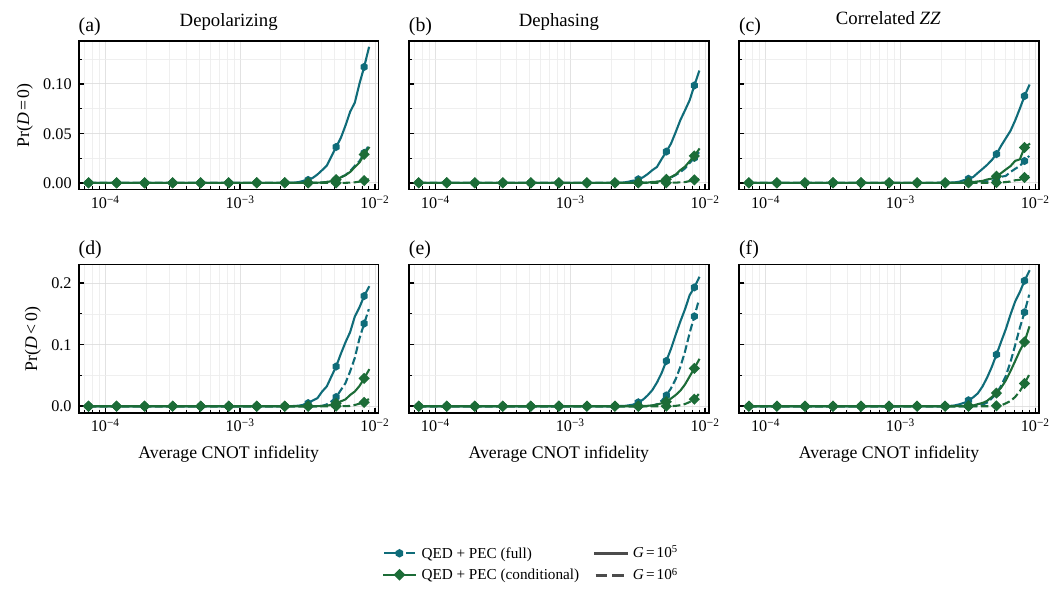}
\caption{Frequencies of zero and negative values of the signed denominator in the 90-case finite-budget benchmark for budgets of $10^5$ (solid) and $10^6$ (dashed) CNOTs. All such estimates are included in the reported RMSE.}
\label{fig:denominators}
\end{figure*}

Figure~\ref{fig:budgets} compares five estimators across the 90 finite-budget benchmark cases (three- to six-spin TFIM and XXZ over 62 strengths), where unencoded PEC achieves the lowest median RMSE over much of the grid while the full hybrid suffers strong variance amplification at high noise. Figures~\ref{fig:biasvariance} and~\ref{fig:denominators} separate residual bias, variance coefficients, and $Z$-basis zero/negative denominator frequencies for these 90 cases. Figure~\ref{fig:cadence} varies one circuit parameter at a time around an anchor of four spins, $t=2$, 16 Trotter steps, and a four-step check interval across 336 distinct physical conditions at $G=10^6$ (12 check intervals, five widths from two to six spins, 15 depths from 4 to 32 steps at $\delta=7.5\times10^{-4}$, plus nine calibration offsets at three infidelities across three Pauli channels).

\subsection{Held-out selection and checks}

\begin{figure*}[tp]
\centering
\includegraphics[width=0.90\textwidth]{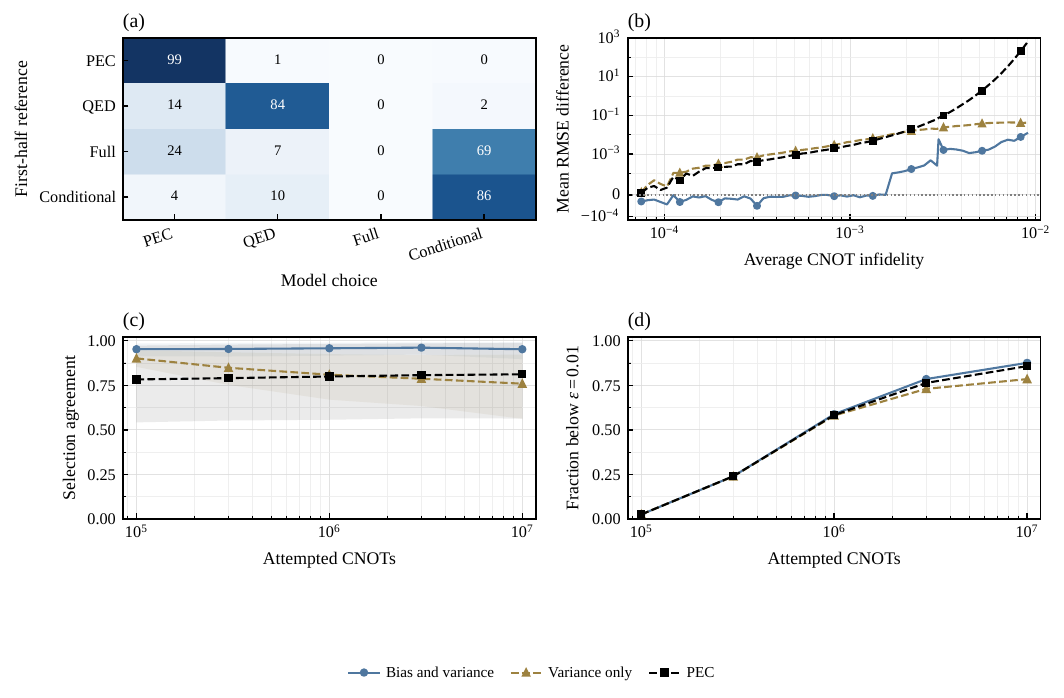}
\caption{Held-out method selection across 60 circuits, evaluated relative to the noiseless circuit. (a) Row-normalized percentages comparing the selected method with the first-half empirical reference. (b) Mean second-half RMSE difference at $G=10^6$, using a linear scale below $10^{-4}$. (c) Selection agreement with 95\% family-bootstrap intervals. (d) Fraction of circuits reaching $\mathrm{RMSE}\le 0.01$.}
\label{fig:heldout}
\end{figure*}

We test oracle bias-and-variance selection among PEC, QED, full hybrid, and conditional hybrid on 60 held-out cases (new times, check intervals, MFIM, and cluster models), splitting the 1,024 Monte Carlo trials into two halves of 512 for empirical reference selection and evaluation. At $G=10^6$, bias-and-variance selection agrees with the first-half reference in 95.8\% of conditions (versus 80.9\% for variance-only selection and 79.9\% for PEC), while the fraction reaching RMSE 0.01 rises only from 58.3\% (PEC) to 58.8\% at nominal calibration (Fig.~\ref{fig:heldout}; 0.50-percentage-point gain from one of ten held-out families, 95\% paired family-bootstrap interval 0 to 1.51 percentage points; agreement bands use 4,000 family resamples).

\begin{figure*}[tp]
\centering
\includegraphics[width=0.92\textwidth]{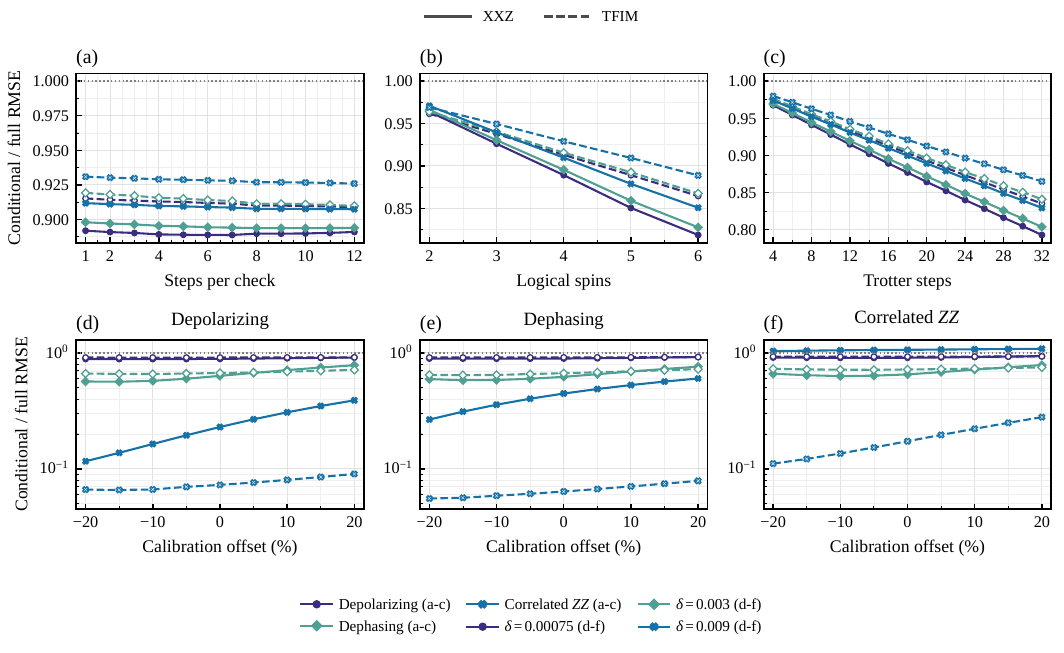}
\caption{Conditional-to-full hybrid RMSE ratios at $t=2$ and $G=10^6$ for the XXZ (solid) and TFIM (dashed) models. (a--c) Sweeps over 12 check intervals, 5 widths, and 15 depths at $\delta=7.5\times10^{-4}$. (d--f) Dependence on 9 calibration offsets. Markers reflect four paired observable ratios evaluated relative to the noiseless circuit, with values below 1 favoring the conditional inverse.}
\label{fig:cadence}
\end{figure*}

\begin{figure*}[tp]
\centering
\includegraphics[width=0.90\textwidth]{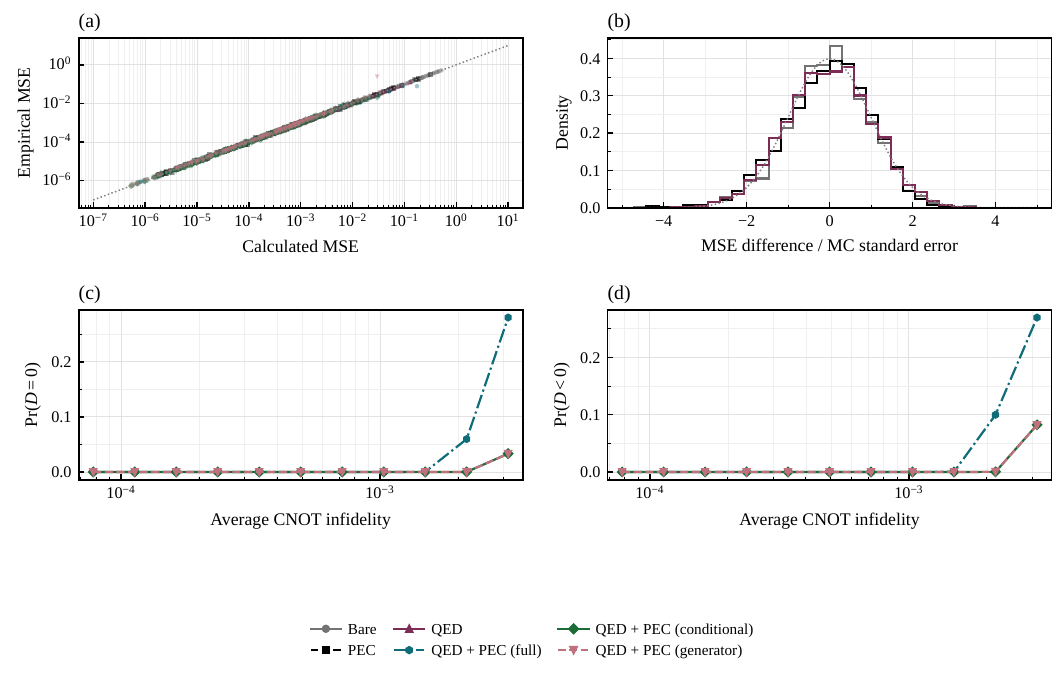}
\caption{Validation of the finite-sample MSE. (a) Calculated versus sampled MSE for conditions with $\Pr(D\le0)<10^{-3}$. (b) Differences in units of the estimated standard error, shown alongside a normal reference distribution. (c,d) Exact probabilities of zero and negative denominators for the four-spin TFIM under depolarizing noise at $G=10^6$ (256 Monte Carlo trials).}
\label{fig:finitecheck}
\end{figure*}

\begin{figure*}[tp]
\centering
\includegraphics[width=0.90\textwidth]{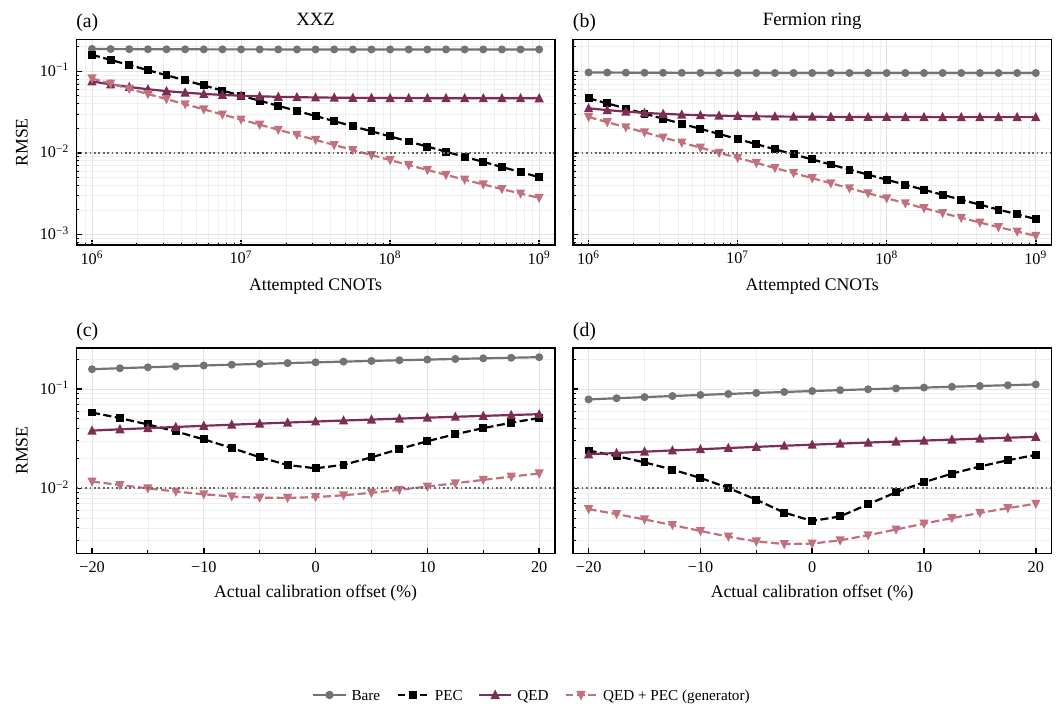}
\caption{Calibration sensitivity relative to exact evolution for four-spin XXZ and fermion-ring circuits at a nominal CNOT infidelity of $3\times10^{-4}$. (a,b) RMSE as a function of budget (25 values) under nominal calibration. (c,d) RMSE across 17 calibration offsets at $G=10^8$ using a fixed nominal inverse. The horizontal line indicates $\mathrm{RMSE}=0.01$.}
\label{fig:calibration}
\end{figure*}

In Fig.~\ref{fig:finitecheck}(a,b), analytical and sampled MSEs agree within four estimated standard errors in 99.79\% of regular conditions ($\Pr(D\le0)<10^{-3}$); panels~(c,d) show high-noise regimes where 256 trials poorly resolve rare large errors. Comparing exact finite-sample MSE against the large-sample approximation (asymptotic bias squared plus leading variance) across all six estimators on the 336 Fig.~\ref{fig:cadence} conditions at $G=10^6$ changes the chosen method in 38 of 1,344 pairs (largest discrepancy: four-spin XXZ under dephasing, where the approximation picks the generator hybrid at exact RMSE 1.11 instead of QED at 0.411), while both agree on RMSE 0.01 reachability in all 8,064 method--observable pairs. Finally, Fig.~\ref{fig:calibration} shows the four-spin XXZ and fermion-ring budget and calibration-offset scans against exact evolution.

\clearpage
\bibliography{references}

\end{document}